\documentclass[man,floatsintext]{apa7}

\usepackage{lipsum}

\usepackage[american]{babel}
\usepackage{csquotes}
\usepackage[
  backend=biber,
  style=authoryear,
  sorting=nyt,
  sortcites=false,
  citetracker=true,
  maxcitenames=2,
  mincitenames=1,
  uniquelist=false,
  uniquename=false,
  maxbibnames=999,
  giveninits=true,
  dashed=false
]{biblatex}
\AtEveryCitekey{%
  \ifciteseen{}{\defcounter{maxnames}{999}}%
}

\AtBeginBibliography{%
}

\usepackage{hyperref}
\hypersetup{hidelinks} 
\usepackage{upgreek} 
\usepackage{adjustbox}
\usepackage{graphicx}
\usepackage{tikz}
\usetikzlibrary{arrows.meta}

\tikzset{
    observed/.style={
        rectangle, draw=black, fill=white,
        minimum size=0.8cm, inner sep=0pt
    },
    latent/.style={
        circle, draw=black, fill=white,
        minimum size=0.8cm, inner sep=0pt
    },
    modelpath/.style={
        -{Stealth[length=2.2mm]}, line width=0.8pt
    },
    directpath/.style={
        modelpath, red, dashed
    },
    covariance/.style={
        {Stealth[length=2.2mm]}-{Stealth[length=2.2mm]},
        line width=0.8pt
    },
    panel/.style={
        draw=black, line width=0.8pt
    }
}
\usepackage{amsfonts}
\usepackage{amsmath,amssymb}
\usepackage{systeme,mathtools}
\usetikzlibrary{positioning,arrows.meta,quotes}
\usetikzlibrary{shapes,snakes}
\usetikzlibrary{bayesnet}
\tikzset{>=latex}
\tikzstyle{a} = [rectangle, draw, minimum height=7em, minimum width=7em]
\tikzstyle{b} = [rectangle, draw, minimum height=13em, minimum width=10em]
\tikzstyle{c} = [rectangle, draw, minimum height=8em, minimum width=11em]
\tikzstyle{d} = [line, draw, minimum height=8em, minimum width=11em]

\newcommand{\ubrace}[2]{{\underbrace{#1}_{#2}}} 

\ExplSyntaxOn

\NewDocumentCommand{\multiubrace}{mmm}
 {
  \egreg_multiubrace:nnn {#1} {#2} {#3}
 }

\cs_new_protected:Nn \egreg_multiubrace:nnn
 {
  \int_step_inline:nn { \tl_count:n {#1} }
   {
    \ubrace
     {
      \vphantom{#1} \tl_item:nn {#1} {##1}
     }
     {
      \tl_item:nn {#2} {##1}
     }
    \tl_item:nn {#3} {##1}
   }
 }

\ExplSyntaxOff
\usepackage{placeins}
\usepackage{algorithm}
\usepackage{algpseudocode}
\AtEveryCitekey{}

\title{Detection of Direct Effects in Growth Mixture Models with Lasso Penalties}
\shorttitle{Direct effects detection in GMMs}

\author{
Yuqi Liu\textsuperscript{1}\\
Zsuzsa Bakk\textsuperscript{1}\\
Ethan M. McCormick\textsuperscript{2}\\
Mark de Rooij\textsuperscript{1}
}

\affiliation{
\textsuperscript{1}Methodology and Statistics Unit\\
Institute of Psychology\\
Leiden University\\
Leiden, Netherlands\\[1em]
\textsuperscript{2}School of Education\\
University of Delaware\\
Newark, Delaware, USA
}
\leftheader{Weiss}

\abstract{Longitudinal data are often analyzed using the growth mixture model (GMM) that identifies subgroups with different growth trajectories. When available, covariates can be included to predict class membership. However, covariates may also have direct effects (DEs) on growth factors. With multiple covariates, detecting these DEs can be challenging. Sequential model comparisons developed for detecting DEs on observed indicators in latent class analysis may be unstable when applied to latent growth factors in GMMs. Motivated by penalized approaches for detecting differential item functioning, we develop a minorization-maximization (MM) algorithm to detect DEs from covariates to growth factors in penalized GMMs with a fixed number of classes. We compare the post-selection refit and expectation–maximization–maximization pipelines, which perform unpenalized refitting after penalized estimation converges and within each EM iteration, respectively. Using two empirical examples, we illustrate both pipelines and examine how including selected DEs affects the interpretation of the fitted classes. In a simulated example, we assess the recovery of direct effects and parameter estimation accuracy.

}

\keywords{Growth mixture models, direct effects, lasso}

\begin{document}

\raggedbottom
\maketitle

\section{Introduction}
The growth mixture model (GMM) is a latent variable approach for analyzing longitudinal data, which stands at the intersection of the latent class analysis (LCA) and the latent curve model (LCM; \cite{muthenFiniteMixtureModeling1999}).
The GMM uses the latent class structure to identify unobserved subpopulations with distinct growth trajectories and, like LCMs, describes the repeated measures within classes through latent growth factors. Within each class, the distribution of these growth factors captures individual variation around the class-specific average growth trajectory. \textcite{robinsonScienceStudentScientist2018}, for example, used a GMM to study trajectories of students' science identity and identified three latent classes reflecting qualitatively distinct developmental patterns.

After identifying growth trajectories of classes, researchers are often interested in understanding the antecedents of individual differences in growth trajectories by including external covariates. In a GMM, covariates can be specified as predictors in different parts of the model. Typically, covariates predict latent class membership (the effect of $x_1$ on ${c}$, as visualized by the blue line in Figure \ref{fig:GMM_example}), thereby explaining why individuals are more likely to belong to one latent class rather than another. However, covariates may predict the class-specific growth factors, such as the latent intercept ($\eta_\mathrm{I}$), the latent slope ($\eta_\mathrm{S}$), or both (visualized by the red lines in Figure \ref{fig:GMM_example}), thereby explaining why individuals within the same class differ in their initial status and/or rate of change. Note that covariates may also have effects on individual repeated measures ($y_t$) conditional on class membership and the latent growth factors. In this study, we focus on the within-class effects of covariates on the growth
factors and refer to these effects as \textit{direct effects} (DEs).
This flexibility is substantively useful, but it also requires researchers to decide not only which covariates to include, but also where their effects should be specified. Therefore, incorporating covariates into GMMs involves a more complex specification problem than simply adding predictors for class membership. 

\begin{figure}[t!]
    \centering
    \resizebox{0.7\textwidth}{!}{
    \begin{tikzpicture}

    \node [circle,draw=black,fill=white,inner sep=0pt,minimum size=0.8cm] (c) at (0,0) {\large $c$};
    \node [circle,draw=black,fill=white,inner sep=0pt,minimum size=0.8cm] (i) at (-1.7,0-2) {\large $\eta_0$};
    \node [circle,draw=black,fill=white,inner sep=0pt,minimum size=0.8cm] (s) at (1.7,0-2) {\large $\eta_1$};
    
    \node [rectangle,draw=black,fill=white,inner sep=0pt,minimum size=0.8cm] (y1) at (0-6.4,0-4) {\large $y_1$};
    \node [rectangle,draw=black,fill=white,inner sep=0pt,minimum size=0.8cm] (y2) at (0-3.2,0-4) {\large $y_2$};
    \node [rectangle,draw=black,fill=white,inner sep=0pt,minimum size=0.8cm] (y3) at (0,0-4) {\large $y_3$};
    \node [rectangle,draw=black,fill=white,inner sep=0pt,minimum size=0.8cm] (y4) at (0+3.2,0-4) {\large $y_4$};

    \node [mark size=0.5pt,color=black] (dot1) at (0+4.8,0-4) {$\pgfuseplotmark{*}$};
    \node [mark size=0.5pt,color=black] (dot2) at (0+4.5,0-4) {$\pgfuseplotmark{*}$};
    \node [mark size=0.5pt,color=black] (dot3) at (0+5.1,0-4) {$\pgfuseplotmark{*}$};
    
    \node [rectangle,draw=black,fill=white,inner sep=0pt,minimum size=0.8cm] (yt) at (0+6.4,0-4) {\large $y_T$};

    \node [rectangle,draw=black,fill=white,inner sep=0pt,minimum size=0.8cm] (x1) at (0-4,0) {\large $x_1$};

    \path [draw,->] (c) edge (i);
    \path [draw,->] (c) edge (s);
    \path [draw,<->] (s) edge [bend right] node [right] {} (i); 
    
    \path [draw,->] (i) edge (y1);
    \path [draw,->] (i) edge (y2);
    \path [draw,->] (i) edge (y3);
    \path [draw,->] (i) edge (y4);
    \path [draw,->] (i) edge (yt);
    \path [draw,->] (s) edge (y1);
    \path [draw,->] (s) edge (y2);
    \path [draw,->] (s) edge (y3);
    \path [draw,->] (s) edge (y4);
    \path [draw,->] (s) edge (yt); 

    \path [draw,->,color=blue] (x1) edge (c);
    \draw[directpath] (x1) -- (i);
    \draw[directpath] (x1) -- (s); 

    \node[a,fit=(c)(i)(s)(x1)(y1)(y2)(y3)(y4)(yt)
    (dot1)(dot2)(dot3)
    ](container) {};

\end{tikzpicture}
    }
    \caption{Growth mixture model with covariate $x_1$, where $y_t(t=1,\dots, T)$ is a vector of indicators that are directly regressed on the latent intercept and slope variables measured at $t$ time points (i.g., $y_{1}, y_{2}, \dots, y_{t}$), $c$ is the latent class variable, $\eta_0$ is the latent intercept variable, and $\eta_1$ is the latent slope variable.}
    \label{fig:GMM_example}
\end{figure}


The uncertainty in specifying covariate effects creates a risk of model misspecification, such as omitting existing DEs or including unnecessary ones. The risk of omitting existing DEs is particularly relevant when covariates are specified only as predictors of latent class membership, because this imposes the restrictive assumption that the association between covariates and repeated measures is fully accounted for by class membership, with no remaining associations between covariates and class-specific growth factors. When such associations between covariates and growth factors exist in the population, constraining the corresponding DEs to zero misspecifies the within-class mean
structure and can bias estimates of covariate effects on class membership \parencite{asparouhovAuxiliaryVariablesMixture2014,liuTwoStepEstimatorGrowth2026}.

This specification uncertainty is closely tied to the estimation strategy used for GMMs with covariates. A common strategy is the one-step maximum-likelihood (ML) approach \parencite{vermuntLatentClassModeling2010, dialloApplicationThreeStepApproach2017}, in which covariate effects, latent classes, and within-class growth parameters are jointly estimated. Because all model parameters are estimated at once, changing or misspecifying the covariate effects may influence the identified latent classes. Evidence from LCA illustrates this concern. Simulation results from \textcite{nylund-gibsonCovariatesMixtureModeling2016} show that omitting direct effects from covariates to observed indicators can lead to the overextraction of latent classes. 
Alternative stepwise approaches provide a different strategy for including covariates into mixture models. These approaches first identify the latent classes and then estimate the covariate effects in subsequent steps. Commonly used stepwise approaches include the two-step approach \parencite{bakkTwoStepEstimationModels2018} and the three-step maximum likelihood approach \parencite{vermuntLatentClassModeling2010}, which perform well and have been successfully extended to the context of GMMs \parencite{dialloApplicationThreeStepApproach2017}. Although these stepwise approaches are less sensitive to covariate misspecification than the one-step approach, when DEs are omitted in GMMs, the estimates of covariate effects on class membership can still be biased \parencite{asparouhovAuxiliaryVariablesMixture2014}. Methodological advances have therefore modified stepwise approaches to accommodate direct effects when they are known to exist \parencite{vermuntHowPerformThreeStep2021}. Such modified approaches can produce unbiased parameter estimates in GMMs when the relevant DEs are correctly specified \parencite{liuTwoStepEstimatorGrowth2026}. However, their implementation requires researchers to know in advance which covariates directly affect which growth factors. When this information is unavailable, methods are needed to identify the DEs that should be included in the model.

\subsection{Existing Methods for Detecting Direct Effects}

Research on detecting DEs in LCA provides useful insights for addressing this problem. In LCA, DEs from covariates to observed indicators allow the indicator distributions to vary with covariate values within the same latent class, representing measurement non-invariance (MNI), also discussed in terms of differential item functioning (DIF) in item response theory models \parencite{janssenDetectionModelingDirect2019}. The DEs considered in the present GMM framework are conceptually analogous. More precisely, covariates remain associated with observed outcomes after conditioning on latent class membership. The difference lies in how we model this association. In LCA, covariates directly affect observed indicators, whereas in the present GMM framework, covariates may also affect latent growth factors, which in turn influence the repeated measures, as shown in Figure~\ref{fig:DIF_DE_comparison}. This conceptual connection motivates considering methods developed for detecting DEs in LCA, while the difference in model structure requires examining their applicability to GMMs.

\begin{figure}[t]

    \centering
\resizebox{1.0\textwidth}{!}{%
  \begin{tikzpicture}[font=\large, line width=0.6pt]

    \begin{scope}

        \draw[panel] (-0.8,-1.35) rectangle (9.3,4.9);

        \node[observed] (xA) at (0,4) {$x_1$};
        \node[latent] (theta) at (4.2,4) {$\theta$};

        \node[observed] (a1) at (0,0) {$y_1$};
        \node[observed] (a2) at (1.7,0) {$y_2$};
        \node[observed] (a3) at (3.4,0) {$y_3$};
        \node[observed] (a4) at (5.1,0) {$y_4$};
        \node at (6.8,0) {$\cdots$};
        \node[observed] (aJ) at (8.5,0) {$y_J$};

        \draw[modelpath] (xA.east) -- (theta.west);

        \foreach \y in {a1,a2,a3,a4,aJ}{
            \draw[modelpath]
                (theta.south) -- (\y.north);
            \draw[directpath]
                (xA.south) -- (\y.north west);
        }

        \node at (4.25,-0.9)
            {(a) DIF detection in IRT models};

    \end{scope}

    \begin{scope}[xshift=10.6cm]

        \draw[panel] (-0.8,-1.35) rectangle (9.3,4.9);

        \node[observed] (xB) at (0,4) {$x_1$};
        \node[latent] (c) at (4.2,4) {$c$};
        \node[latent] (i) at (2.7,1.9) {$\eta_0$};
        \node[latent] (s) at (5.7,1.9) {$\eta_1$};

        \node[observed] (b1) at (0,0) {$y_1$};
        \node[observed] (b2) at (1.7,0) {$y_2$};
        \node[observed] (b3) at (3.4,0) {$y_3$};
        \node[observed] (b4) at (5.1,0) {$y_4$};
        \node at (6.8,0) {$\cdots$};
        \node[observed] (bT) at (8.5,0) {$y_T$};

        \draw[modelpath] (xB.east) -- (c.west);
        \draw[modelpath] (c.south) -- (i.north);
        \draw[modelpath] (c.south) -- (s.north);

        \draw[covariance]
            (i.north east)
            to[out=45,in=135,looseness=1.3]
            (s.north west);

        \foreach \y in {b1,b2,b3,b4,bT}{
            \draw[modelpath]
                (i.south) -- (\y.north west);
            \draw[modelpath]
                (s.south) -- (\y.north east);
        }

        \draw[directpath]
            (xB.south) -- (i.north west);
        \draw[directpath]
            (xB.south) -- (s.north west);
        \foreach \y in {b1,b2,b3,b4,bT}{
            \draw[directpath]
                (xB.south) -- (\y.north west);
           
        }

        \node at (4.25,-0.9)
            {(b) DE detection in GMMs};

    \end{scope}

    \end{tikzpicture}%
    }
    \caption{
        Candidate direct effects on observed items in IRT models, and on latent growth factors and repeated measures in GMMs.
        Red dashed arrows represent candidate effects of $x_1$ on the
        observed items conditional on the latent trait $\theta$
        in panel (a), and effects of $x_1$ on the latent intercept
        $\eta_0$, slope $\eta_1$, and repeated measures $y_t$ within classes in panel (b).
        In panel (b), $c$ denotes the latent class variable,
        $y_1,\ldots,y_T$ are repeated measures, and the curved
        double-headed arrow represents the within-class
        residual covariance between the growth factors. In panel (b), the proposed procedure selects direct effects on the growth factors.
    }
    \label{fig:DIF_DE_comparison}
\end{figure}

Several methods have been proposed for detecting DEs in LCA and finite mixture models. For LCA, previous research proposed using residual and fit statistics to detect DEs, such as bivariate residuals (BVR; \cite{janssenDetectionModelingDirect2019}). The BVR detects the possible location of DEs by checking the residual correlation between the covariates and the observed indicators in LCA. However, standard BVR can not be directly generalized to the context of GMMs, because the DEs of interest in this paper are on the unobserved latent growth factors. A residual association between a covariate and an observed repeated measure, therefore, does not indicate whether the misspecification arises from a DE on growth factors or other components of GMMs. Alternatively, other possible methods, including using score statistics (e.g., expected parameter changes [EPC]; \cite{Oberski2013AMC}) and inferential tests (e.g., Wald test) can also be used to detect DEs. EPC reflects how much a fixed parameter is expected to change if it is freely estimated. Wald tests evaluate whether a DE is significant or not. These detection procedures are effective, but \textcite{janssenDetectionModelingDirect2019} found that BVR and EPC are less effective when the number or the strength of DEs is large.
Another study proposed a modelling procedure for detecting DEs of covariates on latent class indicators in finite mixture models \parencite{masynMeasurementInvarianceDifferential2017}, which is motivated by the differential item functioning (DIF) detection method applied in the item response theory (IRT) and multiple indicator multiple cause (MIMIC) frameworks. In brief, the procedure involves a sequence of likelihood-ratio (LR) based model comparisons, with potential covariate effects on each indicator evaluated separately to identify DEs. Previous studies have shown that MIMIC-based procedures are effective for detecting DIF in factor models and LCA \parencite{bakkLatentClassAnalysis2024,wangMIMICMethodScale2009,willseComparisonMultipleIndicatorsMultipleCauses2008}. However, because each candidate DE is evaluated through additional model fitting and comparison, the number of compared models grows rapidly as the number of covariates and candidate DEs increases. This becomes especially cumbersome in GMMs, where each covariate may directly affect each growth factor for each class. Moreover, repeated LR tests raise concerns about multiple testing and inflated false positive rates \parencite{bakkLatentClassAnalysis2024,masynMeasurementInvarianceDifferential2017}. These limitations motivate an alternative framework that can evaluate multiple candidate DEs simultaneously rather than through a long sequence of separate model comparisons.

More recently, regularization methods have been proposed for detecting DEs and DIF, allowing multiple potential effects to be evaluated simultaneously. \textcite{depaoliUsingSmallVariancePriors2025} proposed a DE detection method in conditional LCA using Bayesian regularization methods with small-variance priors. Their simulation results showed that this method performs well when the DE structure was relatively sparse (i.e., only impacts a single repeated measure or no indirect effect), but the false positive rate increases when the covariate affects multiple indicators and latent class variables. This may lead to concerns in GMMs, where covariates are commonly used to predict class membership but also directly affect growth factors. A more recent study investigates Bayesian shrinkage prior approaches for variable selection within GMMs \parencite{heoBayesianVariableSelection2026}. They considered covariates that predict both class membership and growth factors, and compared several shrinkage priors. Simulation results show that the selection performance in GMMs can be sensitive to the choice of shrinkage prior, class size, effect heterogeneity, and covariate correlation. Together, these studies illustrate the potential of Bayesian regularization for covariate effect selection, while highlighting the sensitivity of selection performance to model structure and estimation choices.

In related frequentist literature, Lasso-type regularized estimation methods have been proposed for DIF detection in the context of IRT models \parencite{tibshiraniRegressionShrinkageSelection1996,bauerSimplifyingAssessmentMeasurement2020,belzakImprovingAssessmentMeasurement2020}. Although the Lasso penalty facilitates selection by shrinking candidate DIF coefficients to zero, it also shrinks non-zero coefficients.
One approach to reducing this shrinkage bias is to separate variable selection or DE detection from coefficient estimation. \textcite{meinshausenRelaxedLasso2007} proposed this approach, called the relaxed lasso, which first uses lasso to select variables, and then refits the model only including the identified effects without penalty.
 \textcite{wangUsingLassoAdaptive2023} extended lasso regularization to multidimensional IRT models for detecting uniform and non-uniform DIF. In this case, the authors noted that the resulting shrinkage bias may propagate across EM iterations and affect DIF identification. To mitigate this problem, they proposed an expectation-maximization-maximization (EMM) algorithm, where in each EM iteration, a penalized M-step identifies the DIF effects to retain, followed by an unpenalized M-step in which the selected DIF coefficients are freely estimated. The resulting parameter estimates are then used in the next E-step. Their simulations showed that lasso EMM generally improved DIF detection relative to lasso EM, particularly with larger samples. 
These developments provide a methodological basis for investigating frequentist penalized DE selection in GMMs. In this setting, candidate DEs link covariates to latent growth factors within classes, and their estimation is coupled with the updating of posterior class probabilities and class-specific growth parameters. Applying regularization therefore requires an estimation procedure that adapts to this joint structure. Considering the shrinkage bias introduced by the penalization, it also raises the question of how to combine penalized selection with unpenalized re-estimation for reducing the bias, whether this should be performed after fitting the penalized model, or within each EM iteration before updating the posterior class probabilities.

This study focuses on the detection of covariate DEs within GMMs using lasso-type penalties. The main contributions are as follows. First, we extend regularized DE selection to GMMs within a frequentist framework, where candidate DEs are specified from covariates to latent growth factors, rather than from covariates to observed indicators as in LCA or items as in IRT. Second, we develop an EM-minorization-maximization (EM-MM) algorithm for simultaneously estimating the penalized GMM parameters and selecting candidate DEs. We consider and compare two pipelines for implementing the model selection process, namely the post-selection refit (PSR) pipeline and the EMM pipeline. 

The remainder of this article is structured as follows. First, we specify the GMM and GMMs with covariates. Second, we develop an EM-MM algorithm for estimating parameters and detecting DEs in R \parencite{Rpackage}. We also discuss and compare two pipelines for model selection. Third, we illustrate the proposed algorithm and compare the two pipelines using two real-data examples and a simulated dataset. The real-data examples demonstrate the selected models with and without DEs for a fixed number of classes. We examine changes in parameter estimates, individual class assignments, and substantive interpretation after accounting for DEs, compared to the model without DEs. The simulated dataset illustrates the recovery of DE structure and parameters. For numerical verification, we refit the corresponding models in LatentGOLD \parencite{vermunt2025latentgold}. We conclude this paper with a discussion of the findings, limitations, and directions for future research.

\section{The GMM and GMM with Covariates}

The GMM stands at the intersection of latent class analysis and latent curve modeling. Before specifying the GMM, we start by specifying a linear latent curve model with $T$ ($t = 1,\dots, T$) time points. Assuming $\mathbf{y}_i$ is a $T\times1$ vector of observed repeated measures for individual $i$ ($i=1,\ldots, N$), the individual variation in trajectories is captured using latent growth factors, as specified below,
\begin{equation}\label{eq:lcm}
  \mathbf{y}_i=\bm{\Lambda}\boldsymbol{\upeta}_i+\boldsymbol{\upepsilon}_i,
\end{equation}
where $\boldsymbol{\upeta}_i$ is a $P\times1$ vector of latent growth factors (e.g., for a linear growth pattern captured by a latent intercept and a slope, $P=2$.) and $\boldsymbol{\upepsilon}_i$ is a $T\times1$ vector of time‐specific residuals. The $\boldsymbol{\Lambda}$ is a $T\times P$ loading matrix that contains the time scores for the corresponding growth factors. 

Next, we can specify the latent growth factors $\boldsymbol{\upeta}_i$ as,

\begin{equation}\label{eq:eta}
\boldsymbol{\upeta}_i=\boldsymbol{\upalpha}+\boldsymbol{\upzeta}_i,
\end{equation}
where  $\boldsymbol{\upalpha}$ and $\boldsymbol{\upzeta}_i$ are $P\times1$ vectors of means and individual deviations (residuals) from the mean of growth factors, respectively. Here, the residuals of $\mathbf{y}_i$ and $\boldsymbol{\upeta}_i$ are assumed to be independent and normally distributed, which $\boldsymbol{\upepsilon}_i\sim \mathrm{MVN}(\mathbf{0},\bm{\Theta}_{\epsilon})$ and $\boldsymbol{\upzeta}_i\sim \mathrm{MVN}(\mathbf{0},\bm{\Psi})$. This gives a model-implied mean vector $\boldsymbol{\upmu}= \bm{\Lambda}\boldsymbol{\upalpha}$ and variance-covariance matrix $\boldsymbol{\Sigma}=\bm{\Lambda}\bm{\Psi}\bm{\Lambda}^{\prime} + \bm{\Theta}_{\epsilon}$ for $\mathbf{y}_i$.

The LCM usually assumes that individuals are samples from a single homogeneous population and vary around one mean growth trajectory, while the GMM relaxes this assumption by assuming the sample is drawn from a finite number of homogeneous subpopulations. The GMM introduces a categorical latent class variable $c_i$ to exhaustively capture these mutually exclusive subpopulations. Therefore, each class allows for its class-specific growth trajectories. For the $k_{th}$ class $(k=1,\dots, K)$, the $\mathbf{y}_i$ is distributed as,
\begin{equation}\label{eq:gmm_class}
  \mathbf{y}_i\mid \big( c_i=k \big) \sim \mathrm{MVN}\!\Big(\boldsymbol{\upmu}^{(k)},\ \bm{\Sigma}^{(k)}\Big),
\end{equation}
where the superscript indicates the class label, and $K$ is the total number of classes (subpopulations). The marginal distribution of $\mathbf{y}_i$, denoted by $f(\mathbf{y}_i)$, can be expressed using a finite mixture distribution of $K$ normal components,
\begin{equation}\label{eq:gmm_mix}
  f(\mathbf{y}_i)=\sum_{k=1}^K \pi^{(k)}\, f^{(k)}(\mathbf{y}_i).
\end{equation}

\noindent The $\pi^{(k)}$ denotes the mixing proportion for the $k_{th}$ class and the $f^{(k)}(\mathbf{y}_i)$ is multivariate normal density of repeated measures for the $k_{th}$ class, with class-specific mean $\boldsymbol{\upmu}^{(k)} = \boldsymbol{\Lambda}\boldsymbol{\upalpha}^{(k)}$ and variance-covariance matrix $\boldsymbol{\Sigma}^{(k)} =  \bm{\Lambda}\bm{\Psi}^{(k)}\bm{\Lambda}^{\prime} + \bm{\Theta}^{(k)}_{\epsilon}$. Typically, we hold the $\boldsymbol{\Lambda}$ to be invariant across classes, while $\boldsymbol{\alpha}^{(k)}$, $\boldsymbol{\Psi}^{(k)}$, and $\boldsymbol{\Theta}_{\epsilon}^{(k)}$ differ across classes. The $\pi^{(k)}$ are parameterized via a multinomial logit with reference class $k=1$,
\begin{equation}\label{eq:mixing}
  \pi^{(k)}=\frac{\exp(\gamma_0^{(k)})}{\sum_{\ell=1}^{K}\exp(\gamma_0^{(\ell)})},\qquad \gamma_0^{(1)}=0,
\end{equation}
such that $\pi^{(k)} >0,$ $ \sum_{k=1}^K\pi^{(k)}=1$. The $\gamma_0^k$ is the log odds of the $k_{th}$ class membership relative to the reference class, and $ \gamma_0^{(1)}=0$ for identification.

In GMMs, covariates can enter the model as predictors of the class membership. These associations are expressed via multinomial logistic regression. Let $\mathbf{x}^{\mathrm{raw}}_i$ denote the $Q\times1$ vector of covariates for individual $i$, where $Q$ is the number of covariates. To facilitate subsequent penalization of the direct effects, we define $\mathbf{x}_i=\mathbf{S}^{-1}
\left(\mathbf{x}^{\mathrm{raw}}_i-\bar{\mathbf{x}}\right),$
where $\bar{\mathbf{x}}=(\bar{x}_1,\ldots,\bar{x}_Q)^\prime$ contains the sample means of the covariates, and $\mathbf{S}=\mathrm{diag}(s_1,\ldots,s_Q)$ contains their standard deviations. 
The conditional class-membership probabilities are given by

\begin{equation}\label{eq:mixing}
  \pi_i^{(k)}= P(c_i = k\mid\mathbf{x}_i)=\frac{\exp(\gamma_0^{(k)} + \mathbf{x}_i^\prime\boldsymbol{\upgamma}^{(k)})}{\sum_{\ell=1}^{K}\exp(\gamma_0^{(\ell)} + \mathbf{x}_i^\prime\boldsymbol{\upgamma}^{(\ell)})},  \qquad k=1,\ldots,K.
\end{equation}

Taking class 1 as the reference category, $\gamma_0^{(k)}$ and $\boldsymbol{\upgamma}^{(k)}$ are the intercept and the $Q\times1$ vector of regression coefficients for the log-odds of membership in class $k$ relative to class 1, respectively.
For identification, we set $\gamma_0^{(1)}=0$ and $\boldsymbol{\upgamma}^{(1)}=\mathbf{0}$.

The covariates may also explain the within-class interindividual variability across time, serving as predictors of class-specific growth factors. The relationship can be expressed as,

\begin{equation}\label{eq:eta}
\boldsymbol{\upeta}_i^{(k)}=\boldsymbol{\upalpha}^{(k)}+\mathbf{B}^{(k)}\mathbf{x}_i+\boldsymbol{\upzeta}_i,
\qquad\boldsymbol{\upzeta}_i \mid \big(c_i=k,\mathbf{x}_i \big) \sim\mathrm{MVN}
\left(\mathbf{0},\boldsymbol{\Psi}^{(k)}\right).
\end{equation}

\noindent Here, $\mathbf{B}^{(k)}$ is a $P\times Q$ matrix of regression coefficients ($\beta_{pq}^{(k)}$) representing the direct effects of the covariates on the latent growth factors in class $k$. The $P\times1$ vector $\boldsymbol{\upalpha}^{(k)}$ contains
the class-specific growth-factor regression intercepts. The $P\times P$ matrix $\boldsymbol{\Psi}^{(k)}$ is the class-specific residual variance-covariance matrix of the latent growth factors, representing within-class variability
not explained by the covariates.

Under the measurement model specified above, assuming that the growth-factor residuals and measurement errors are
conditionally independent given $c_i$ and $\mathbf{x}_i$, we have the conditional distribution of $\mathbf{y}_i$ within class $k$ as,

\begin{equation}\label{eqs: marginal_y_i}
\mathbf{y}_i \mid \big(\mathbf{x}_i,c_i=k \big) \sim
\mathrm{MVN}\left(\boldsymbol{\upmu}_i^{(k)},
\boldsymbol{\Sigma}^{(k)}\right),
\end{equation}
with the model-implied mean vector 
$\boldsymbol{\upmu}_i^{(k)}=
\boldsymbol{\Lambda}\left(\boldsymbol{\upalpha}^{(k)}+\mathbf{B}^{(k)}\mathbf{x}_i
\right),$
and the variance-covariance matrix as $
\boldsymbol{\Sigma}^{(k)}=\boldsymbol{\Lambda}
\boldsymbol{\Psi}^{(k)}\boldsymbol{\Lambda}^{\prime}+
\boldsymbol{\Theta}^{(k)}_{\epsilon}
$ for the $k_{th}$ class.
For detecting DEs, we impose penalties on the $\mathbf{B}^{(k)}$ that collect all DE candidates. In the following section, we present the proposed algorithm for maximizing the resulting penalized log-likelihood.

\section{Estimation Algorithm for DE Detection}

For a given number of classes ($K$), we first formulate the observed-data log-likelihood and the penalized log-likelihood, then describe the proposed estimation algorithm to iteratively estimate the model parameters.


\subsection{Log-likelihood Function}

For each class, we impose a class-specific residual covariance structure with equal residual variances across measurement occasions and zero residual covariances ($\sigma^{2(k)}_\epsilon\mathbf{I}_{T}$), and specify $\boldsymbol{\Psi}^{(k)}$ as an unstructured covariance matrix for the latent growth factors. 
Let $\boldsymbol{\Theta}=(\boldsymbol{\Theta}_c,\boldsymbol{\Theta}_w)$
denote the collection of all model parameters, including the class-membership parameters $\boldsymbol{\Theta}_c$ and the within-class parameters $\boldsymbol{\Theta}_w$. The class-membership parameters are $\boldsymbol{\Theta}_c=(\boldsymbol{\upgamma}_0,\boldsymbol{\Gamma})$ from Equation~\ref{eq:mixing},
where $\boldsymbol{\upgamma}_0$ and $\boldsymbol{\Gamma}$
contain the logistic intercepts and regression coefficients, respectively, for the non-reference classes $k=2,\ldots,K$.
The within-class parameters are collected in
$\boldsymbol{\Theta}_w=(\boldsymbol{\Theta}_w^{(1)},\ldots,\boldsymbol{\Theta}_w^{(K)})$,
 where $\boldsymbol{\Theta}_w^{(k)}=(
\boldsymbol{\upalpha}^{(k)},\mathbf{B}^{(k)},\boldsymbol{\Psi}^{(k)},\sigma_{\epsilon}^{2(k)})$ for $k=1,\ldots,K$, the parameters that form $f^{(k)}(\mathbf{y}_i)$ in Equation~\ref{eq:gmm_mix}.

The corresponding observed-data likelihood of $\mathbf{y}_i$ given standardized $\mathbf{x}_i$ for individual $i$ is,
    \begin{equation}
L_i(\boldsymbol{\Theta})=f(\mathbf{y}_i\mid \mathbf{x}_i;\boldsymbol{\Theta})=\sum_{k=1}^K \pi_i^{(k)}\, f^{(k)}\!(\mathbf y_i\mid\mathbf{x}_i;\boldsymbol{\Theta}_w^{(k)}),
\end{equation}
where \(\pi_i^{(k)}=P(c_i=k\mid \mathbf{x}_i;\boldsymbol{\Theta}_c)\) is the individual mixing proportion for class \(k\), and \(f^{(k)}(\mathbf{y}_i\mid \mathbf{x}_i;\boldsymbol{\Theta}^{(k)}_w)\) is the class-specific conditional normal density of \(\mathbf{y}_i\) within class \(k\). 
The $\pi_i^{(k)}$ is modeled using a multinomial logistic regression as defined in Equation~\ref{eq:mixing}. The class-specific conditional density is given by
\begin{equation}\label{eq:class_density}
f^{(k)}(\mathbf{y}_i\mid \mathbf{x}_i;\boldsymbol{\Theta}^{(k)}_w)
=
(2\pi)^{-T/2}
\left|\boldsymbol{\Sigma}^{(k)}\right|^{-1/2}
\exp\left[
-\frac{1}{2}
\left(\mathbf{y}_i-\boldsymbol{\upmu}_i^{(k)}\right)^{\prime}
\left(\boldsymbol{\Sigma}^{(k)}\right)^{-1}
\left(\mathbf{y}_i-\boldsymbol{\upmu}_i^{(k)}\right)
\right],
\end{equation}
where $\boldsymbol{\upmu}_i^{(k)}$ and $\boldsymbol{\Sigma}^{(k)}$ are the class-specific mean vector and covariance matrix, respectively. Assuming independence across individuals,
the observed-data likelihood for the full sample $N$ is
\begin{equation}\label{eq:obs_lik}
L(\boldsymbol{\Theta})
=
\prod_{i=1}^{N}L_i(\boldsymbol{\Theta})
=
\prod_{i=1}^{N}
\left[
\sum_{k=1}^{K}
\pi_i^{(k)}
f^{(k)}(\mathbf{y}_i\mid \mathbf{x}_i;\boldsymbol{\Theta}^{(k)}_w)
\right].
\end{equation}
The maximum likelihood estimates are obtained by maximizing the corresponding observed-data log-likelihood,
\begin{equation}\label{eq:obs_loglik}
\widehat{\boldsymbol{\Theta}}
=
\operatorname*{arg\,max}_{\boldsymbol{\Theta}}
\ell(\boldsymbol{\Theta}),
\end{equation}
where
\begin{equation}\label{eq:obs_loglik_full}
\ell(\boldsymbol{\Theta})
=
\log L(\boldsymbol{\Theta})
=
\sum_{i=1}^{N}
\log
\left[
\sum_{k=1}^{K}
\pi_i^{(k)}
f^{(k)}(\mathbf{y}_i\mid \mathbf{x}_i;\boldsymbol{\Theta}^{(k)}_w)
\right].
\end{equation}

\subsection{Penalized Log-likelihood Function}

Regularization approaches have been used in IRT models to detect DIF by penalizing parameters representing candidate DIF effects \parencite{wangUsingLassoAdaptive2023,belzakImprovingAssessmentMeasurement2020}. The within-class regression coefficients in $\mathbf{B}^{(k)}$ play an analogous role in GMMs, because each coefficient represents a candidate DE of a covariate on a class-specific growth factor. We therefore impose an elastic-net penalty \parencite{Zou2005elasticnet} on these coefficients to detect DEs, such that negligible effects can be shrunk to zero and the remaining nonzero coefficients constitute the selected DE structure. 

Note that in this paper, we consider only continuous covariates. If one intends to include binary or categorical covariates, the estimation methods need to be updated, and we will return to this point in the discussion section. 
Accordingly, we maximize the following penalized log-likelihood:

\begin{equation}\label{eq: pnl_ll}
    \ell_{\mathrm{pen}}(\boldsymbol{\Theta}) = \ell(\boldsymbol{\Theta})- \lambda\sum_{k=1}^{K}\sum_{p=1}^{P}\sum_{q=1}^{Q}
\left[a\left| {\beta}_{pq}^{(k)}\right|+(1-a)\left( {\beta}_{pq}^{(k)}\right)^2\right],
\end{equation}
where $a\in[0,1]$ is the weight parameter that controls the weight of lasso and ridge components in the elastic-net penalty, and $\lambda>0$ is the penalty parameter that controls the strength of penalization. A high value of $\lambda$ leads to more shrinkage of the coefficients. $\lambda$ is a tuning parameter, which can be chosen through the model selection pipeline as shown in the next section.

\subsection{The Estimation Algorithm}

Given that the class membership is unknown, it is difficult to directly maximize the penalized log-likelihood in Equation~\ref{eq: pnl_ll}, we use the EM framework to simplify the maximization \parencite{muthenFiniteMixtureModeling1999}. Meanwhile, within the M-step, we employ the MM principle \parencite{nguyenIntroductionMajorizationMinimizationAlgorithms2017,heiserConvergentComputationIterative1995,hunterTutorialMMAlgorithms2004} to construct surrogate functions for updating the class-membership and within-class parameters. Thus, we refer to this procedure as the EM-MM algorithm. In this framework, only latent class membership is treated as missing data, and the continuous latent growth factors have been analytically integrated out in the class-specific marginal density \(f^{(k)}(\mathbf{y}_i\mid\mathbf{x}_i;\boldsymbol{\Theta}_w^{(k)})\). We introduce an latent indicator $z_{i}^{(k)}\in\{0,1\}$ with $z_{i}^{(k)}=1$ if $c_i=k$, and $z_{i}^{(k)}=0$ otherwise. Thus, for a given \(K\), \(\lambda\), and \(a\), the penalized complete-data log-likelihood can be written as

\begin{equation}\label{eq:complete_loglik}
\mathrm{CD}\ell_{\mathrm{pen}}(\boldsymbol{\Theta})
=
\sum_{i=1}^{N}
\sum_{k=1}^{K}
z_{i}^{(k)}
\left[
\log \pi_i^{(k)}
+
\log f^{(k)}(\mathbf{y}_i\mid \mathbf{x}_i;\boldsymbol{\Theta}_w^{(k)})\right]-\lambda\sum_{k=1}^{K}\sum_{p=1}^{P}\sum_{q=1}^{Q}
\left[a\left|{\beta}_{pq}^{(k)}\right|+(1-a)\left({\beta}_{pq}^{(k)}\right)^2\right]
.
\end{equation}

In the E-step, we replace the missing $z_{i}^{(k)}$ by their conditional expectation $\tau_{i}^{(k,t)}$ given the observed data and the current parameters $\boldsymbol{\Theta}^{(t)}$. Suppose that at iteration $t$ of the EM loop, the $i$-th individual posterior probability for class $k$ is computed as

\begin{equation}\label{eq:posterior_tau}
\tau_{i}^{(k,t)}
=
E\left(z_{i}^{(k)}\mid \mathbf{y}_i,\mathbf{x}_i;\boldsymbol{\Theta}^{(t)}\right)
=
P\left(c_i=k\mid \mathbf{y}_i,\mathbf{x}_i;\boldsymbol{\Theta}^{(t)}\right),
\end{equation}
Because $z_{i}^{(k)}$ is a binary indicator, its conditional expectation is equal to the posterior probability that individual $i$ belongs to class $k$. By Bayes' rule,
\begin{equation}\label{eq:tau_formula}
\tau_{i}^{(k,t)}
=
\frac{
\pi_i^{(k,t)}
f^{(k)}(\mathbf{y}_i\mid \mathbf{x}_i;\boldsymbol{\Theta}_{w}^{(k,t)})
}{
\sum_{\ell=1}^{K}
\pi_i^{(\ell,t)}
f^{(\ell)}(\mathbf{y}_i\mid \mathbf{x}_i;\boldsymbol{\Theta}_w^{(\ell,t)})
}.
\end{equation}

The posterior probabilities satisfy \(\sum_{k=1}^{K}\tau_{ik}^{(t)}=1, \tau_{ik}^{(t)}>0\) and are held fixed as soft class-membership weights throughout the subsequent M-step at the $t$-th EM iteration.
Taking the conditional expectation of Equation~\ref{eq:complete_loglik} yields the penalized $Q$ function, which can be reorganized and separated into a class-membership block and a within-class block,

\begin{equation}\label{eq:Q_function}
\begin{aligned}
    Q_{\mathrm{pen}}(\boldsymbol{\Theta}\mid \boldsymbol{\Theta}^{(t)})
&=Q_c(\boldsymbol{\Theta}_c\mid \boldsymbol{\Theta}^{(t)})+\sum^K_{k=1}Q_w^{(k)}\left(\boldsymbol{\Theta}_w^{(k)}\mid\boldsymbol{\Theta}^{(t)}\right)
\\&=
\sum_{i=1}^{N}\sum_{k=1}^{K}\tau_{i}^{(k,t)}\log \pi_i^{(k)}
\\&+
\sum_{i=1}^{N}\sum_{k=1}^{K}\tau_{i}^{(k,t)}
\log f^{(k)}(\mathbf{y}_i\mid \mathbf{x}_i;\boldsymbol{\Theta}_w^{(k)})
-
\lambda\sum_{k=1}^K\sum_{p=1}^{P}\sum_{q=1}^{Q}
\left[a\left|{\beta}_{pq}^{(k)}\right|+(1-a)\left({\beta}_{pq}^{(k)}\right)^2\right].
\end{aligned}
\end{equation} 

In the M-step, we therefore update these two parameter blocks separately. Because the penalty is imposed only on the DE matrices $\mathbf{B}^{(k)}$, the penalty terms enter only the within-class parameter updates.

\subsubsection{Update the class-membership parameters}

To update the class-membership parameters, we maximize the class-membership component of the \(Q_{\mathrm{pen}}\) function, defined as,
\begin{equation}\label{eq:Q_class}
Q_c(\boldsymbol{\Theta}_c\mid \boldsymbol{\Theta}^{(t)})
=
\sum_{i=1}^{N}
\sum_{k=1}^{K}
\tau_{i}^{(k,t)}
\log \pi_i^{(k)},
\end{equation}
where \(\pi_i^{(k)}\) is defined in Equation~\ref{eq:mixing}. This corresponds to a multinomial logistic regression weighted by posterior probability $\tau_{ik}$. Equivalently, maximizing $Q_c$ can be expressed as minimizing the negative class-membership objective
$\mathcal{L}_c\left(\boldsymbol{\Theta}_c\mid\boldsymbol{\Theta}^{(t)}\right)=-Q_c\left(\boldsymbol{\Theta}_c\mid\boldsymbol{\Theta}^{(t)}
\right)$.
We minimize this objective using a quadratic majorization strategy adapted from \textcite{rooijMultinomialRestrictedUnfolding2024}. For each non-reference class $k=2,\ldots,K$, we define a the logit linear predictor as $\nu_i^{(k)}=\gamma_0^{(k)}+\mathbf{x}_i^{\prime}\boldsymbol{\upgamma}^{(k)}$
with $\nu_i^{(1)}=0$ for the reference class. Following the quadratic majorization approach, we use the fixed matrix $\mathbf{H}_\gamma=\frac{1}{4}\mathbf{I}$ to replace the second derivative of $\nu_i^{(k)}$ \parencite{bohningMonotonicityQuadraticapproximationAlgorithms1988}.

At the $r$-th inner iteration, let $\nu_i^{(k,r)}$ and
$\pi_i^{(k,r)}$ denote the current logit linear predictor and
corresponding mixing proportion, respectively. The posterior
probabilities $\tau_{i}^{(k,t)}$ remain fixed throughout the inner
iterations. The quadratic surrogate is

\begin{equation}\label{eq:class_surrogate}
\mathcal{M}_c\left(\boldsymbol{\Theta}_c\mid\boldsymbol{\Theta}_c^{(r)}\right)=\frac{1}{8}
\sum_{i=1}^{N}
\sum_{k=2}^{K}
\left[\nu_i^{(k)}-\widetilde{\nu}_i^{(k,r)}\right]^2+C^{(r)},
\end{equation}

\noindent where $\widetilde{\nu}_i^{(k,r)}=\nu_i^{(k,r)}+4\left[\tau_{i}^{(k,t)}
-\pi_i^{(k,r)}\right]$, with $
k=2,\ldots,K$ and $C^{(r)}$ is the constant at the $r$th iteration. Minimizing this surrogate with respect to the class-membership parameters yields
\begin{equation}\label{eq:class_mm_update}
\boldsymbol{\Theta}_c^{(r+1)}
=
\operatorname*{arg\,min}_{\boldsymbol{\Theta}_c}
\sum_{i=1}^{N}
\sum_{k=2}^{K}
\left[
\gamma_0^{(k)}
+
\mathbf{x}_i^{\prime}
\boldsymbol{\upgamma}^{(k)}
-
\widetilde{\nu}_i^{(k,r)}
\right]^2.
\end{equation}

Because the surrogate is separable across the non-reference classes,
this update is equivalent to solving $K-1$ ordinary least-squares problems. The inner iterations continue until the stopping criteria are met, and the resulting estimates are taken as \(\boldsymbol{\Theta}_c^{(t+1)}\). We then update the within-class parameters using the same posterior weights \(\tau_{i}^{(k,t)}\).

\subsubsection{Update the within-class parameters}

To update the within-class parameters, 
we maximize the penalized within-class blocks of the $Q_{\mathrm{pen}}$ function,

\begin{equation}\label{eq:Q_within}
\begin{aligned}
Q_w\left(\boldsymbol{\Theta}_w\mid\boldsymbol{\Theta}^{(t)}\right)=&\sum_{k=1}^{K}Q_w^{(k)}\left(\boldsymbol{\Theta}_w^{(k)}\mid\boldsymbol{\Theta}^{(t)}\right) 
\\={}&
\sum_{k=1}^{K}
\sum_{i=1}^{N}
\tau_{i}^{(k,t)}
\log f^{(k)}
\left(\mathbf{y}_i\mid\mathbf{x}_i;
\boldsymbol{\Theta}_w^{(k)}
\right)-
\\& \lambda
\sum_{k=1}^{K}
\sum_{p=1}^{P}
\sum_{q=1}^{Q}
\left[a\left|{\beta}_{pq}^{(k)}\right|
+(1-a)\left({\beta}_{pq}^{(k)}\right)^2\right],
\end{aligned}
\end{equation}

Because both the class-specific likelihoods and the penalty are separable across classes, we maximize this block separately for \(k=1,\ldots, K\). For class \(k\), the marginal multivariate normal distribution defined in Equation~\ref{eqs: marginal_y_i} yields the following expression for \(Q_w^{(k)}\),

\begin{equation}\label{eq:Q_within_class_expanded}
\begin{aligned}
Q_w^{(k)}
\left(\boldsymbol{\Theta}_w^{(k)}
\mid\boldsymbol{\Theta}^{(t)}\right)
&=-\frac{1}{2}\sum_{i=1}^{N}\tau_{i}^{(k,t)}\left[\log\left|\boldsymbol{\Sigma}^{(k)}
\right|+\left(\mathbf{y}_i-\boldsymbol{\upmu}_i^{(k)}\right)^{\prime}
\left(\boldsymbol{\Sigma}^{(k)}\right)^{-1}\left(\mathbf{y}_i-\boldsymbol{\upmu}_i^{(k)}\right)\right]
\\
&\quad-\lambda
\sum_{p=1}^{P}
\sum_{q=1}^{Q}
\left[ a\left|{\beta}_{pq}^{(k)}
\right|+(1-a)\left({\beta}_{pq}^{(k)}\right)^2\right].
\end{aligned}
\end{equation}

Note that we omitted an additive constant for simplicity. Rather than maximizing this function jointly over all
within-class parameters, we use a blockwise MM procedure adapted
from \textcite{zhouMMAlgorithmsVariance2019}. For each class, the posterior probabilities $\tau_{i}^{(k,t)}$ remain fixed at the estimates of iteration $t$ within the EM loop across the M-step, and the mean parameters ($\boldsymbol{\upalpha}^{(k)}, \mathbf{B}^{(k)}$) alternately update with the variance components ($\boldsymbol{\Psi}^{(k)}, \sigma^{2{(k)}}_\epsilon$). We use superscript $s$ to indicate the alternately iteration of the within-class parameters. For readability, we omit the class superscript $k$ in the within-class updates below.

\paragraph{Update the mean parameters.} At the $s$th inner within-class iteration, for fixed weights $\tau_i^{(t)}$, class-specific variance-covariance matrix $\boldsymbol{\Sigma}^{(s)}=\boldsymbol{\Lambda}\boldsymbol{\Psi}^{(s)}\boldsymbol{\Lambda}^\prime+\sigma^{2(s)}_\epsilon\mathbf{I}_T$, and penalty parameter $\lambda$, updating mean parameters ($\boldsymbol{\upalpha}, \mathbf{B}$) is equivalent to a weighted least-squares problem, with an elastic-net penalty on candidate DE coefficients collected by the $\mathbf{B}$ matrix. We thereby minimize the following loss function after omitting terms constant with respect to the mean parameters,

\begin{equation}\label{eq:fixed_effect_loss}
\begin{aligned}
        L(\boldsymbol{{\upalpha}}, \mathbf{{B}}) =&
    \frac{1}{2}\big(\mathbf{y}-\boldsymbol{\upmu}(\boldsymbol{{\upalpha}},
    \mathbf{{B}})\big )^\prime\mathbf{W}^{(s)}\big(\mathbf{y}-\boldsymbol{\upmu}(\boldsymbol{{\upalpha}},
    \mathbf{{B}})\big) \\
    +&\lambda
\sum_{p=1}^{P}
\sum_{q=1}^{Q}
\left[ a\left|{\beta}_{pq}
\right|+(1-a)\left({\beta}_{pq}\right)^2\right],
\end{aligned}
\end{equation}

\noindent where $\mathbf{W} ^{(s)}=\mathrm{diag}\big(\tau_1^{(t)},\dots,\tau_\mathrm{N}^{(t)}\big)\otimes\big(\boldsymbol{\Sigma}^{(s)}\big)^{-1}$ is the $NT\times NT$ weighted precision matrix, $\mathbf{y}=(\mathbf{y}_1^\prime,\dots,\mathbf{y}_N^\prime)^{\prime}$, and $\boldsymbol{\upmu} =(\boldsymbol{\upmu}^{ \prime}_{1}, \dots,\boldsymbol{\upmu}^{\prime}_{N})^\prime$, with $\boldsymbol{\upmu} (\boldsymbol{ {\upalpha}},
    \mathbf{ {B}})=\mathbf{X}_0\boldsymbol{ {\upalpha}}+ {\mathbf{X}}_{\mathrm{DE}}\mathrm{vec}(\mathbf{ {B}})$. The $\mathbf{X}_0$ is the $NT\times P$ design matrix with $N$ copies of $\boldsymbol{\Lambda}$ matrices stacked vertically, and the ${\mathbf{X}}_{\mathrm{DE}}$ is the $NT\times PQ$ DE design matrix with $N$ block of $( {\mathbf{x}}_{i})^\prime\otimes\boldsymbol{\Lambda}$ matrix stacked vertically.



Given that the lasso term is non-differentiable at zero, we employ the MM principle to allow this term to be majorized by a quadratic term \parencite{cotugnoRegularizedReducedRank2025,hunterVariableSelectionUsing2005,vandeunFlexibleFrameworkSparse2011, derooijSparseConstrainedUnconstrained2025} and iteratively update the mean parameters. Specifically, the lasso term can be written as

\begin{equation}
    \left|{\beta}_{pq}
\right| \leq \frac{{\beta}_{pq}^2}{2\left|{\beta}_{pq}^{(m)}\right|} +\frac{\left|{\beta}_{pq}^{(m)}\right|}{2},
\end{equation}
where ${\beta}_{pq}^{(m)}$ is the current estimate of the candidate DE, and the superscript $m$ indicates the iteration index of the MM inner iteration for updating the mean parameters. For all candidate DEs, we replace the absolute term by a quadratic upper bound at the current estimates. In this way, both lasso and ridge penalties are majorized by a quadratic term. Thus, rather than the original loss function defined in Equation~\ref{eq:fixed_effect_loss},  we minimize this surrogate function defined as,

\begin{equation}
\begin{aligned}
\mathcal{M}_w
\left( {\boldsymbol{\upalpha}}, {\mathbf{B}}\mid {\boldsymbol{\upalpha}}^{(m)},
 {\mathbf{B}}^{(m)}\right)
={}&\frac{1}{2}\left[\mathbf{y}-\boldsymbol{\upmu} \left(
 {\boldsymbol{\upalpha}}, {\mathbf{B}}\right)\right]^\prime
\mathbf{W}^{(s)}\left[\mathbf{y}-\boldsymbol{\upmu} 
\left( {\boldsymbol{\upalpha}}, {\mathbf{B}}\right)\right]
\\
&+\frac{1}{2}\operatorname{vec}( {\mathbf{B}})^\prime
\mathbf{D}^{(m)}\operatorname{vec}( {\mathbf{B}})
+c^{(m)}.\end{aligned}
\end{equation}
where $\mathbf{D}^{(m)}$ is a $PQ\times PQ$ diagonal matrix with diagonal entry 
$\frac{\lambda a}{ {|\beta}_{pq}^{(m)}|}
+2\lambda(1-a)$ with $ {\beta}_{pq}^{(m)}\neq0$, corresponding to the candidate DE from covariates $q$ to growth factor $p$. Here, $c^{(m)}=\frac{\lambda a}{2}\sum_{p=1}^{P}\sum_{q=1}^{Q}| {\beta}_{pq}^{(m)}|$, which does not depend on the parameters being updated, and therefore we omit it when minimizing the surrogate\footnote{
In the numerical implementation, when $\lambda a> 0$, zero and near-zero $\beta_{pq}^{(m)}$ are handled as follows. Diagonal entries of $\mathbf{D}^{(m)}$ exceeding $\epsilon_0^{-1}$
are constrained at this value, where $\epsilon_0=10^{-10}$. For $\beta_{pq}^{(m)}=0$, the corresponding diagonal entry is also set to $\epsilon_0^{-1}$. After solving, the corresponding $\beta_{pq}^{(m)}$ are restored to their values at the beginning of the current inner iteration, to improve numerical stability.}.
We update the penalized and unpenalized block sequentially. First, we update ${\boldsymbol{\upalpha}}$ while holding $ {\mathbf{B}}$ fixed at its current value. We then update $ {\mathbf{B}}$ using the updated intercept vector and the quadratic penalty matrix $\mathbf{D}^{(m)}$.

Updating $\boldsymbol{ {\upalpha}}$ given $\mathbf{{B}}^{(m)}$ is a least-squares problem with solution

\begin{equation}\label{eq:alpha}
    \boldsymbol{ {\upalpha}}^{(m+1)} = \big(\mathbf{X}_0^\prime \mathbf{W}^{(s)}\mathbf{X}_0)^{-1}\mathbf{X}_0^{\prime}\mathbf{W}^{(s)}\big[\mathbf{y}-\mathbf{ {X}}_{\mathrm{DE}}\mathrm{vec}(\mathbf{ {B}}^{(m)})\big],
\end{equation}

Updating $\mathbf{B}$ given $\boldsymbol{\upalpha}^{(m+1)}$ and $\mathbf{D}^{(m)}$ is solved as 

\begin{equation}\label{eq:beta}
\begin{aligned}
\operatorname{vec}( {\mathbf{B}}^{(m+1)})={}&
\left( {\mathbf{X}}_{\mathrm{DE}}^\prime\mathbf{W}^{(s)}
{\mathbf{X}}_{\mathrm{DE}}+\mathbf{D}^{(m)}
\right)^{-1}
{\mathbf{X}}_{\mathrm{DE}}^\prime\mathbf{W}^{(s)}
\left[\mathbf{y}-\mathbf{X}_0{\boldsymbol{\upalpha}}^{(m+1)}
\right].
\end{aligned}
\end{equation}

At each within-class iteration \(s\), the inner MM loop indexed by $m$ is run until its stopping criterion is met.
The resulting standardized-scale estimates returned by the within-class loop for class $k$, denoted by ${\boldsymbol{\upalpha}}^{(s+1)}$ and ${\mathbf{B}}^{(s+1)}$. 

Note that iterative updates of $\mathbf{B}^{(k)}$ tend to contract the candidate DE coefficients towards zero, without automatically producing exact zero coefficients. Thus, we apply a thresholding rule to identify active DEs. For each class \(k\) in EM iteration \(t\), this rule is applied after the within-class loop indexed by \(s\) has met its stopping criterion. Specifically, candidate DEs whose estimates have absolute values below a prespecified threshold (\(\delta>0\ \) \footnote{We follow previous relative studies in IRT models and set $\delta =1\times 10^-5$ \parencite{belzakImprovingAssessmentMeasurement2020}}) are considered inactive and treated as zero for selection. The indices of the activated DEs constitute the class-specific active set. We represent these selections by a $PQ\times K$ binary matrix
$\mathbf{A}_{\lambda}\in\{0,1\}^{PQ\times K}$, with entries defined as

\begin{equation}\label{eq:de_selection}
[\mathbf{A}_{\lambda}]_{jk}
=\begin{cases}
1,& \left|[\operatorname{vec}(\mathbf{B}^{(k)})]_j\right|
  \geq \delta,\\0,& \left|[\operatorname{vec}(\mathbf{B}^{(k)})]_j\right|
  < \delta,\end{cases}
\qquad j=1,\ldots,PQ,\quad k=1,\ldots,K.
\end{equation}

Here, $\mathbf{B}^{(k)}$ contains DE estimates, the row index \(j\) follows the ordering of
$\operatorname{vec}(\mathbf{B}^{(k)})$, and column \(k\) records
the selection indicators for class \(k\).

\paragraph {Update the variance components.}
For fixed weights $w_i =\tau^{(t)}_i$ and the updated mean parameters $\boldsymbol{\upalpha}^{(s+1)}$ and $\mathbf{B}^{(s+1)}$,  define
$\mathbf{e}_i=\mathbf{y}_i-\boldsymbol{\Lambda}
\left(\boldsymbol{\upalpha}^{(s+1)}+\mathbf{B}^{(s+1)}\mathbf{x}_i\right).$
The weighted negative marginal log-likelihood function for the variance components (excluding the additive constant) is given by

\begin{equation}
    L(\boldsymbol{\Psi}, \sigma^2_\epsilon) = \frac{1}{2}\sum^N_{i=1}w_i\big[\mathrm{log}|\boldsymbol{\Sigma}|+\mathbf{e}_i^\prime\boldsymbol{\Sigma}^{-1}\mathbf{e}_i \big]\quad\mathrm{with} \quad\boldsymbol{\Sigma = \boldsymbol{\Lambda\Psi\Lambda}^\prime}+\sigma_\epsilon^2\mathbf{I}_T,
\end{equation}

Here, we employ the MM algorithm proposed by \textcite{zhouMMAlgorithmsVariance2019} for the linear mixed model (LMM) in the context of GMM. They construct two separate surrogate functions to replace the log-determinant and residual quadratic term in the original LMM likelihood function, separating the updating of the random-effect variance component from the updating of the residual variance component. In GMM, because the posterior weights are fixed and nonnegative, weighting and summing the individual objective contributions and their corresponding surrogates preserves the majorization and tangency conditions. This yields the following surrogate for the weighted marginal log-likelihood,

\begin{equation}
\begin{aligned}
      L(\boldsymbol{\Psi},\sigma_\epsilon^2)\leq M^{(s)}(\boldsymbol{\Psi},\sigma_\epsilon^2)
&\coloneqq M\left( \boldsymbol{\Psi},\sigma_\epsilon^2\mid\boldsymbol{\Psi}^{(s)},\sigma_\epsilon^{2(s)}\right)
\\&=M_{\boldsymbol{\Psi}}^{(s)}(\boldsymbol{\Psi})+M_{\sigma_\epsilon^2}^{(s)}(\sigma_\epsilon^2)+C^{(s)}.  
\end{aligned}
\end{equation}

The surrogate equals $ L(\boldsymbol{\Psi},\sigma_\epsilon^2)$ at the current estimates of variance components. The $M_{\boldsymbol{\Psi}}^{(s)}(\boldsymbol{\Psi})$ is the block that only contains the random effect variance component, the $M_{\sigma^2_\epsilon}^{(s)}(\sigma^2_\epsilon) $ is the block that only contains the residual variance component, and $C^{(s)}$ is the constant term at the iteration $s$. The two variance components can therefore be updated by minimizing their respective surrogate blocks.
 
\textcite{zhouMMAlgorithmsVariance2019} shows that to update the $\boldsymbol{\Psi}$ with fixed $w_i$ and $\mathbf{e}_i$, 
$M_{\boldsymbol{\Psi}}^{(s)}$
defined as
\begin{equation}
    M_{\boldsymbol{\Psi}}^{(s)}(\boldsymbol{\Psi}) = \frac{1}{2}\mathrm{tr}\Big[\mathbf{G}^{(s)}\boldsymbol{\Psi}\Big] + \frac{1}{2}\mathrm{tr}\Big[\mathbf{A}^{(s)}\boldsymbol{\Psi}^{-1}\Big], 
\end{equation}
where $\mathbf{G}^{(s)}= \sum^N_{i=1}w_i\boldsymbol{\Lambda}^\prime\big(\boldsymbol{\Sigma}^{(s)}\big)^{-1}\boldsymbol{\Lambda}$, $\mathbf{A}^{(s)}= \sum^N_{i=1}w_i\mathbf{u}_i^{(s)}\big(\mathbf{u}_i^{(s)}\big)^{\prime}$, and $\mathbf{u}_i^{(s)}=\boldsymbol{\Psi}^{(s)}\boldsymbol{\Lambda}^\prime(\boldsymbol{\Sigma}^{(s)})^{-1} \mathbf{e}_i$ need to be minimized. When $\mathbf{A}^{(s)}$ and $\mathbf{G}^{(s)}$ are positive-definite, we have a closed-form solution for $\boldsymbol{\Psi}$ as

\begin{equation}\label{eq:psi}
    \boldsymbol{\Psi}^{(s+1)} = \mathbf{L}^{-T}(\mathbf{L}^\prime\mathbf{A}^{(s)}\mathbf{L})^{1/2}\mathbf{L}^{-1}
\end{equation}
where $\mathbf{L}$ is the lower triangular Cholesky factor of $\mathbf{G}^{(s)}$ ($\mathbf{G}^{(s)} = \mathbf{L}\mathbf{L}^{\top}$).

Furthermore, \textcite{zhouMMAlgorithmsVariance2019} shows that to update the  $\sigma^2_\epsilon$, $M_{\sigma^2_\epsilon}^{(s)}(\sigma^2_\epsilon)$ defined as

\begin{equation}
    M_{\sigma_\epsilon^2}^{(s)}(\sigma_\epsilon^2) = \frac{1}{2}\sum^N_{i=1}w_i\mathrm{tr}\big[(\boldsymbol{\Sigma}^{(s)})^{-1}\big]\sigma_\epsilon^2 +\frac{1}{2}\frac{(\sigma_\epsilon^{2(s)})^2\sum^N_{i=1}w_i\mathbf{e}_i^\prime(\boldsymbol{\Sigma}^{(s)})^{-2}\mathbf{e}_i}
    {\sigma_\epsilon^2}
\end{equation}
should be minimized.
By solving this block, we update $\sigma^2_\epsilon$ as

\begin{equation}\label{eq:sigma2}
    \sigma^{2(s+1)}_\epsilon = \sigma^{2(s)}_\epsilon\sqrt{\frac{\sum^N_{i=1}w_i\mathbf{e}_i^\prime\big(\boldsymbol{\Sigma}^{(s)}\big)^{-2}\mathbf{e}_i}{\sum^N_{i=1}w_i\mathrm{tr}\Big[\big(\boldsymbol{\Sigma}^{(s)}
    \big)^{-1}\Big]}}.
\end{equation}

For each class, a within-class iteration consists of a mean parameter update followed by a variance component update. 
These two updates are repeated until the within-class stopping criterion is met, with the posterior weights held fixed throughout. The M-step is complete once the class-membership parameters and the within-class parameters of all $K$ classes have been updated.

\subsubsection{Convergence and algorithm summary}

After each M-step, we evaluate the penalized observed-data log-likelihood in Equation~\ref{eq: pnl_ll} and check the stopping criterion of the outer EM iterations. If the criterion is met, the algorithm returns the parameter estimates and the class-specific active-set indicator matrix. Otherwise, the updated parameters are used to recompute the posterior class-membership probabilities in the next E-step, and the procedure continues.

For fixed $K$, $\lambda$, and $a$, the parameter updates target the same penalized objective function. 
Provided that each MM surrogate majorizes the corresponding negative block objective and coincides with it at the current iterate, minimizing the surrogate increases or leaves unchanged $Q_{\mathrm{pen}}$, without requiring exact maximization of the original block objective. By the generalized EM ascent property, these updates ensure that the penalized observed-data log-likelihood increases or remains unchanged across outer iterations. The complete EM--MM procedure and its stopping criteria are summarized in Algorithm~\ref{alg:em-mm}.

\begingroup
\small
\begin{algorithm}
\caption{EM--MM for GMMs with elastic-net penalties}
\label{alg:em-mm}
\begin{algorithmic}[1]
\Require $\mathbf{Y},\mathbf{X},\boldsymbol{\Lambda}$; $\boldsymbol{\Theta}^{(0)} =\big(\boldsymbol{\Theta}_c,\boldsymbol{\Theta}_w\big),K$; $\lambda,a,\delta$; $\epsilon_t,\epsilon_s,\epsilon_{\rm in}$; iteration limits $t_{\max},s_{\max},n_{\rm in}$.
\Ensure Penalized estimates $\boldsymbol{\widehat\Theta}$ and DE-selection indicators $\mathbf{\widehat A_\lambda}$.
\State Fix $\gamma^{(1,0)}_0=0, \boldsymbol{\upgamma}^{(1,0)}=0$ as the reference; evaluate $\ell_{\rm pen}^{(0)}$ by (14).
\For{$t=0,\ldots,t_{\max}-1$}
  \State \textbf{E-step:} compute $\pi_i^{(k,t)}, f_i^{(k,t)},\tau_i^{(k,t)}$ by (6), (10), (17).
  \State \textbf{M-step:} hold all $\tau_i^{(k,t)}$ fixed until every parameter block has been updated.

\State Update $\boldsymbol{\Theta}_c^{(t+1)}$ by iterating the MM update in (21), starting from $\boldsymbol{\Theta}_c^{(t)}$, until the inner stopping rule for $Q_c$ is met.
  \For{$k=1,\ldots,K$}
    \State Set $\boldsymbol{\Theta}_w\gets\boldsymbol{\Theta}_w^{(k,t)}$,with $\boldsymbol{\Theta}_w=
(\boldsymbol{\upalpha},\mathbf{B},
 \boldsymbol{\Psi},\sigma_\epsilon^2)$.
\State Set $w_i\gets\tau_i^{(k,t)}$ and $Q_{\rm old}\gets Q_w^{(k)}(\boldsymbol{\Theta}_w\mid\boldsymbol{\Theta}^{(t)})$.
    \For{$s=0,\ldots,s_{\max}-1$}


\Repeat

    \State $\mathbf{D}\gets
    \operatorname{diag}_{j=1}^{PQ}\left\{
    \frac{\lambda a}
    {| {\beta}_{pq}^{(m)}|}
    +2\lambda(1-a)
    \right\}$.

    \State Update $\boldsymbol{ {\upalpha}}$ by (27),
    then $\mathbf{ {B}}$ by (28),
    holding $\boldsymbol{\Psi}$ and $\sigma_\epsilon^2$ fixed.

\Until{inner stopping for $L$ in (24) or $n_{\rm in}$ updates}
\State $(\boldsymbol{\upalpha}^{(s+1)},\mathbf{B}^{(s+1)})
\gets(\boldsymbol{{\upalpha}},\mathbf{{B}})$.


\State Update $\boldsymbol{\Psi}^{(s+1)}$ and $\sigma^{2^(s+1)}$ by (33), (35),
using \(\boldsymbol{\upalpha}^{(s+1)},\mathbf{B}^{(s+1)}\).
      \State $Q_{\rm new}\gets Q_w^{(k)}(\boldsymbol{\Theta}_w\mid\boldsymbol{\Theta}^{(t)})$ by (23).
      \State \textbf{if} $d(Q_{\rm new},Q_{\rm old})<\epsilon_s$ \textbf{then break}; otherwise $Q_{\rm old}\gets Q_{\rm new}$.
    \EndFor
    \State $\boldsymbol{\Theta}_w^{(k,t+1)}\gets\boldsymbol{\Theta}_w$; Update column $k$ of $\mathbf{A}_{\lambda}$ using \eqref{eq:de_selection}.
  \EndFor
  \State Assemble $\boldsymbol{\Theta}^{(t+1)}$; evaluate $\ell_{\rm pen}^{(t+1)}\gets\ell_{\rm pen}(\boldsymbol{\Theta}^{(t+1)})$ by (14).
  \State \textbf{if} $d(\ell_{\rm pen}^{(t+1)},\ell_{\rm pen}^{(t)})<\epsilon_t$ \textbf{then break}.
\EndFor
\State \Return $\widehat{\boldsymbol{\Theta}}\gets\boldsymbol{\Theta}^{(t+1)}$ and $\mathbf{\widehat{A}}_\lambda\gets \mathbf{A}_\lambda$.
\end{algorithmic}
\vspace{-4pt}
\noindent\textit{Inner stopping.} Stop when $d(J_{\rm new},J_{\rm old})<\epsilon_{\rm in}$ or after $n_{\rm in}$ updates,
with $J=Q_c$ or $L$ as indicated and $d(u,v)=2|u-v|/(|u|+|v|)$.
\end{algorithm}

\endgroup

\section{Parameter Tuning and Model Selection}

The EM–MM algorithm described above estimates the model parameters and identifies active DEs for a given value of $\lambda$. The choice of $\lambda$ and the corresponding DE structure, however, remains to be determined. We therefore consider a grid of candidate values ${\lambda_1,\dots,\lambda_M}$, equally spaced on the log scale from $\lambda_{\min}$ to $\lambda_{\max}$, where $M$ denotes the number of grid points. For each dataset, we choose a positive $\lambda_{\min}$ such that all candidate DEs are identified as active, and we choose a $\lambda_{\max}$ such that all candidate DEs are identified as inactive. To improve computational efficiency, models are fitted sequentially along this grid, with the converged parameter estimates from each fit as the warm start used to initialize the next fit \parencite{friedmanRegularizationPathsGeneralized2010}. Given that penalization also shrinks the coefficients of retained DEs, we combine penalized estimation with unpenalized re-estimation to reduce shrinkage bias on the coefficients. We consider two model-selection pipelines, post-selection refit (PSR) and expectation–maximization–maximization (EMM), which differ in when the unpenalized step is performed \parencite{meinshausenRelaxedLasso2007,wangUsingLassoAdaptive2023}.

\paragraph{PSR}
The PSR pipeline performs unpenalized refitting after penalized estimation has been completed over the entire $\lambda$ path. For each $\lambda$, the EM–MM algorithm yields the penalized estimates $\widehat{\boldsymbol{\Theta}}_{\lambda}^{\mathrm{pen}}$ and the corresponding DE structure $\widehat{\mathbf{A}}_{\lambda}$. We retain each distinct DE structure once. For each retained structure, we refit the GMM without penalization, constraining inactive DE coefficients at zero while re-estimating the active DE coefficients and all other free model parameters. The posterior class membership probabilities are recomputed at each E-step. Refitting proceeds until convergence, yielding the estimates $\widehat{\boldsymbol{\Theta}}_{\lambda}^{\mathrm{PSR}}$.

\paragraph{EMM} 
PSR holds the selected DE structure fixed during unpenalized refitting. However, shrinkage during the preceding penalized fits may spread within the EM loop and may have influenced both the subsequent posterior class membership probabilities and the resulting DE structure. To reduce the influence of shrinkage on subsequent posterior updates and DE selection, we adapt the EMM algorithm proposed by \textcite{wangUsingLassoAdaptive2023} to the GMM setting.

For each fixed $\lambda$, the EMM algorithm performs one E-step followed by two M-steps within each iteration. At iteration $t$, the E-step computes the posterior class membership probabilities using the current parameter estimates. The first M-step updates the model parameters under the penalty specified by $\lambda$ and identifies the current DE structure, denoted by $\widehat{\mathbf{A}}_{\lambda}^{(t+1)}$. Holding the posterior probabilities from the current E-step fixed, the second M-step performs unpenalized updates while constraining the non-active DEs to zero and freely estimating the active DEs based on $\widehat{\mathbf{A}}_{\lambda}^{(t+1)}$, while also re-estimating the growth-factor intercept and variance components. The resulting parameter estimates are then used to compute the posterior probabilities in the next E-step. The DE structure is re-identified at each subsequent penalized M-step. These iterations continue until the stopping criteria are met, yielding the final estimates $\widehat{\boldsymbol{\Theta}}_{\lambda}^{\mathrm{EMM}}$.

\paragraph{Model selection}
We use the modified Bayesian information criterion (BIC\footnote{We report the modified BIC, in which the complexity penalty depends only on the number of retained DE coefficients, rather than all freely estimated parameters in standard BIC. Both criteria should rank the candidate models in the same order when the number of classes and other model constraints (e.g., $\boldsymbol{\Theta}_\epsilon^{(k)}, \boldsymbol\Lambda$) are the same across candidate models.
}) to compare the candidate models obtained within each pipeline \parencite{panPenalizedModelBasedClustering2}. Here, modified BIC is evaluated at the final estimates from each pipeline,

\begin{equation}
    \mathrm{Modified\space BIC}_{\lambda}^{(r)}
    =-2\log L\!\left( \widehat{\boldsymbol{\Theta}}_{\lambda}^{(r)}\right)+
    \log N\sum_{k=1}^{K}\left\|
        \!\widehat{\mathbf{B}}_{\lambda}^{(k,r)}
    \right\|_0,\qquad r\in\{\mathrm{PSR},\mathrm{EMM}\},
\end{equation}
where $L$ denotes the observed-data likelihood, $N$ is the sample size, and the total number of nonzero DE coefficients is given by
$\sum_{k=1}^{K}\left\|\!\widehat{\mathbf{B}}_{\lambda}^{(k,r)}
    \right\|_0= \sum_{k=1}^{K}\sum_{p=1}^{P}\sum_{q=1}^{Q} I\!\left(\widehat{\beta}_{pq,\lambda}^{(k,r)} \neq 0\right).$
Within each pipeline, the candidate model with the smallest
modified BIC is selected. 

\section{Real Data Illustrations}

\subsection{C19PRC study}
We drew data from the COVID--19 Psychological Research Consortium (C19PRC; \cite{shevlinPsychologicalResponsesCOVID192023}), which is a longitudinal study that aims to understand the adult psychological and social adjustments to the pandemic. The analytic sample contained $537$ participants\footnote{We excluded participants with missing values on any variable used in the analysis and those with zero GAD scores across all five waves.}, whose generalized anxiety disorder (GAD) scores were measured at five waves from 2020 to 2021. Four continuous baseline variables were included as covariates, namely, age, the loneliness score, the death anxiety score, and the obsessive-compulsive (OCI) symptom score.

Here, we focus on DE detection in GMMs with a fixed number of classes and on how the selected DEs affect parameter estimation and result interpretation. More precisely, we used a two-class GMM with four covariates because it is the simplest setting to illustrate how DEs can differ across
classes. We first fitted an unpenalized two-class GMM with all 16 candidate DEs in \textsc{LatentGOLD} (version 6.1, LG) and used the resulting parameter estimates as starting values for both pipelines. We then ran both pipelines on an initial $\lambda$ grid and reran them on a common refined grid, adding $\lambda$ values around the value that minimized the modified BIC in each initial run. Details on initialization and grid refinement are provided in Appendix A.
We compared the DE structures selected by the PSR and EMM, along with the model fit and parameter estimates of the resulting models. 
 In addition, we fitted a two-class GMM with the selected DE structure and the same model constraints in \textsc{LatentGOLD} as a numerical verification, to see whether it attains similar solutions and parameter estimates to our proposed algorithm. We also fitted a base model in LG, which is a two-class GMM with the same structure of covariate effects on the class membership, and without DEs. We further compare this base model with our selected model with DEs on how the estimated class proportions, class assignments, class-specific growth parameters, and the corresponding practical interpretation differ after modeling the DEs in GMMs. The models estimated by LG were fitted using covariates on their original scales. To facilitate the comparison with LG, we transformed the estimated parameters that were obtained from both pipelines back to the original scales before reporting. The corresponding formulas are provided in Appendix C, and the analysis R code can be found in the first author's GitHub.

Table~\ref{tab:1.c19prc-model-fit} shows the observed-data log-likelihood values, modified BIC, and the number of estimated DEs in the base model, selected models by PSR and EMM, and the refit of the selected model by LG. The results indicated that the resulting models have the same DE structures selected by the PSR and EMM and attained similar log-likelihood (LL) values as the refitted model with the same DE structure using LG. Compared with the base model without DEs, the models with DEs have lower modified BIC and higher log-likelihood. In these two-class GMMs, the results indicate that the selected models with six DEs sufficiently improve the model fit, thereby compensating for the BIC penalty imposed due to the increased complexity. 

\begin{table}[t!]
\centering
\caption{Model fit for the two-class C19PRC application ($N = 537$).}
\label{tab:1.c19prc-model-fit}
\begin{minipage}{\linewidth}
\centering\small

\begin{tabular*}{\linewidth}{@{\extracolsep{\fill}}lrrrr@{}}
\toprule
Model & DEs & LL & Modified BIC & $\Delta$ modified BIC\\
\midrule
Base   & $0$ & $-6736.490$ & $13472.980$ & $0.000$\\
PSR    & $6$ & $-6673.233$ & $13384.182$ & $-88.798$\\
EMM    & $6$ & $-6673.228$ & $13384.172$ & $-88.808$\\
LG-6DE & $6$ & $-6673.227$ & $13384.170$ & $-88.810$\\
\bottomrule
\end{tabular*}

\par\smallskip
\raggedright\footnotesize
\textit{Note.} LL = observed-data log-likelihood. DEs = number of
retained direct effects. Base is the model without DEs fitted in
\textsc{LatentGOLD}. LG-6DE is the \textsc{LatentGOLD} refit of the DE
structure selected by both pipelines. $\Delta$modified BIC is calculated relative to the base model fitted by LG.
\end{minipage}
\end{table}

Table~\ref{tab:2.c19prc-de-estimates} reports the estimated growth factor mean parameters and the selected DEs for the base model, selected models by PSR and EMM, and the refit model by LG.
The estimated DE coefficients are consistent across the selected models by PSR and EMM and the refit model by LG. In class 1, the loneliness and OCI scores have positive effects on predicting the latent intercept and slope factors, while age also has a positive effect on the latent slope. This indicates that in class 1, individuals who have higher loneliness or OCI scores are likely to have a higher expected initial GAD score after holding other covariates fixed. Older individuals or individuals with higher loneliness or OCI tend to show a higher rate of change in their GAD score conditioning on other covariates. In class 2, only loneliness has a positive effect on the latent slope factor, indicating individuals with higher loneliness scores are likely to decrease more slowly in their GAD scores. More precisely, the identified DEs indicate that the association between covariates and repeated measures can also be explained by the within-class growth factors. Thus, when fitting the two-class GMMs in this dataset, it may not be sufficient to model these associations only through class membership as in the base model. 
In addition, after specifying the DEs, the class-specific growth factor means are modeled as a function of covariates rather than a constant.
For example, the expected average initial GAD score of class 1 is 8.6 in the base model. After considering the individual loneliness and OCI scores, the conditional expected initial GAD score is defined as $2.2 + 0.6070\times\mathrm{loneliness}+0.1296\times\mathrm{OCI}$ in the selected model by PSR. Taking the sample means of the covariates as the reference values, we can compare the class-specific growth trajectory among the base model, the selected model, and the refit model, which can also be visualized in Figure~\ref{fig:c19prc-trajectories}. Here, in class 1, the expected means of latent intercept change from 8.6 in the base model to around 7 in the model selected by PSR, and the means of latent slope change from -0.26 to around -0.18 in the PSR model.

\begin{table}[t!]
\centering
\caption{Growth-factor mean parameters and direct effects in the base model, selected two-class models, and the refitted model.}
\label{tab:2.c19prc-de-estimates}
\begin{minipage}{\linewidth}
\centering\small
Panel A: Latent Intercept\par\smallskip

\begin{tabular}{lcccccc}
\toprule
Class & Model & $\mu_I$ & Age & Loneliness & Death anxiety & OCI\\
\midrule
1 & Base & $8.625$ & \textemdash{} & \textemdash{} & \textemdash{} & \textemdash{}\\
 & PSR & $2.200$ & \textemdash{} & $0.6070$ & \textemdash{} & $0.1296$\\
 & EMM & $2.194$ & \textemdash{} & $0.6068$ & \textemdash{} & $0.1298$\\
 & LG-6DE & $2.191$ & \textemdash{} & $0.6067$ & \textemdash{} & $0.1298$\\
\addlinespace
2 & Base  & $1.938$ & \textemdash{} & \textemdash{} & \textemdash{} & \textemdash{}\\
 & PSR & $1.353$ & \textemdash{} & \textemdash{} & \textemdash{} & \textemdash{}\\
 & EMM & $1.349$ & \textemdash{} & \textemdash{} & \textemdash{} & \textemdash{}\\
 & LG-6DE & $1.347$ & \textemdash{} & \textemdash{} & \textemdash{} & \textemdash{}\\
\bottomrule
\end{tabular}
\par\medskip
Panel B: Latent Slope\par\smallskip

\begin{tabular}{lcccccc}
\toprule
Class & Model & $\mu_S$ & Age & Loneliness & Death anxiety & OCI\\
\midrule
1 & Base & $-0.260$ & \textemdash{} & \textemdash{} & \textemdash{} & \textemdash{}\\
 & PSR & $-1.243$ & $0.0178$ & $0.0268$ & \textemdash{} & $0.0011$\\
 & EMM & $-1.241$ & $0.0177$ & $0.0268$ & \textemdash{} & $0.0011$\\
 & LG-6DE & $-1.240$ & $0.0177$ & $0.0268$ & \textemdash{} & $0.0011$\\
\addlinespace
2 & Base  & $-0.103$ & \textemdash{} & \textemdash{} & \textemdash{} & \textemdash{}\\
 & PSR & $-0.282$ & \textemdash{} & $0.0354$ & \textemdash{} & \textemdash{}\\
 & EMM & $-0.281$ & \textemdash{} & $0.0353$ & \textemdash{} & \textemdash{}\\
 & LG-6DE & $-0.281$ & \textemdash{} & $0.0352$ & \textemdash{} & \textemdash{}\\
\bottomrule
\end{tabular}
\par\smallskip
\raggedright\footnotesize
\textit{Note.} Dashes denote the corresponding model coefficients were constrained at zero. Base stands for the base model without DEs. LG-6DE was fitted with the direct-effect structure selected by both pipelines.
\end{minipage}
\end{table}

Furthermore, focusing on the individual level, the class assignments also differed between the base model and the models with selected DEs, despite the number of classes being fixed. The agreement on class assignment with the base model has adjusted Rand indices (ARIs) of 0.5130 for the model using PSR and 0.5076 for both the model using EMM and the refitted model using LG. More precisely, compared to the base model, PSR reassigned 76 (14.2\% of the sample) individuals, whereas EMM and LG reassigned 77 individuals (14.3\%). All the reassigned individuals were classified into Class 2 with lower initial GAD scores under the base model, and into Class 1 with higher initial GAD scores under the model with selected DEs. Across three models with selected DEs, the class assignments were highly consistent. The ARI was 0.9925 between PSR and EMM, and between PSR and LG, and 1.000 between EMM and LG. These results show that including the selected DEs changed individual class assignments in this two-class analysis, and three models with selected DEs yielded highly consistent class assignments.

\begin{figure}[htbp]
  \centering
  \resizebox{0.8\linewidth}{!}{%
    \input{Figures/fig1_c19prc_trajectories}%
  }
  \caption{Model-implied trajectories of the two-class growth mixture models. Covariates held at sample means. Percentages denote the class proportions.}
  \label{fig:c19prc-trajectories}
\end{figure}

\FloatBarrier

\subsection{CHARLS study}

In this application, we used data from the China Health and Retirement Longitudinal Study (CHARLS; \cite{zhaoChinaHealthRetirement2013}). The CHARLS data ($N=445$ \footnote{We excluded all missing values in the repeated measures and covariates.}) contain four repeated measures of cognitive ability of aging people with diabetes collected from 2011 to 2018, and three continuous baseline covariates, including the participants' baseline age, their grip strength measure, and their body mass index (BMI). 

To focus on DE detection in GMM with a fixed number of classes, we fitted a two-class GMM with three covariates and implemented the PSR and EMM pipelines for selecting DEs from 12 candidate effects. Note that we set the class number to 2 for illustrative purposes. Then, we refit the models with the same selected DE structure and constraints using LG as numerical verification. We also compare fit measures, parameter estimates, and interpretations between the selected models and the LG refits. We initialized both pipelines and refined the \(\lambda\) grid as described in Appendix A, and the analysis R code can be found in the first author's GitHub.

Table~\ref{tab:4.charls-model-selection} shows the observed-data log-likelihood (LL) values, modified BIC, the number of estimated DEs, and the difference in modified BIC ($\Delta$ modified BIC) between the selected no-DE model and 1-DE model within each pipeline. Both PSR and EMM select the GMM without DE based on modified BIC in the CHARLS data. Despite the 1-DE models for both pipelines attaining higher LL values than the no-DE model, their modified BIC values were higher by 0.630 for PSR and 0.426 for EMM. This indicated that the improvement in model fit resulting from estimating one extra parameter does not offset the penalty arising from increased model complexity. 

\begin{table}[t!]
\centering
\caption{Model selection for the two-class CHARLS application.}
\label{tab:4.charls-model-selection}
\begin{minipage}{\linewidth}
\centering\small

\begin{tabular*}{\linewidth}{@{\extracolsep{\fill}}lrrrr@{}}
\toprule
Model & DEs & LL & Modified BIC & $\Delta$modified BIC\\
\midrule
PSR (no DE) & $0$ & $-4063.998$ & $8127.995$ & $0.000$\\
PSR (one DE) & $1$ & $-4061.263$ & $8128.625$ & $0.630$\\
\addlinespace
EMM (no DE) & $0$ & $-4064.069$ & $8128.138$ & $0.000$\\
EMM (one DE) & $1$ & $-4061.233$ & $8128.564$ & $0.426$\\
\bottomrule
\end{tabular*}
\par\smallskip
\raggedright\footnotesize
\textit{Note.} Models labelled (no DE) are the selected models by modified BIC. For each pipeline, the PSR (one DE) and EMM (one DE) are the candidates with the lowest modified BIC among models retaining at least one direct effect for PSR and EMM, respectively. $\Delta$modified BIC is calculated relative to the selected no-DE model within the corresponding pipeline.
\end{minipage}
\end{table}


Panel A of Table~\ref{tab:3.charls-parameter-estimates} reports the estimated within-class parameters, and Panel B reports the class membership parameters for the selected model by PSR and EMM and the corresponding LG refit. The estimated parameters are highly consistent across the three fits. For the within-class parameters, given that the selected models do not include DEs, the expected class-specific cognitive ability trajectory does not depend on the covariates, unlike in the selected C19PRC fits. For example, the expected initial cognitive score is around 13.11 for class 1 and 11.26 for class 2. The average rate of change is around 0.03 for class 1 and -0.71 for class 2, indicating a relatively stable trajectory in class 1 and a declining trajectory in class 2. With no DEs selected, the three covariates are only used to predict class membership. Taking class 1 as the reference class, older age, lower BMI, and lower grip strength are associated with higher odds of membership in class 2, while holding other covariates constant. In addition, for individual class assignments, the ARI is 0.9465 between PSR and LG, 0.8776 between EMM and LG, and 0.8275 between PSR and EMM.

\begin{table}[t!]
\centering
\caption{Parameter estimates for the selected and baseline two-class CHARLS models.}
\label{tab:3.charls-parameter-estimates}
\begin{minipage}{\linewidth}
\centering\small
Panel A: Within-class parameters\par\smallskip

\begin{tabular}{llrrrrrr}
\toprule
Class & Model & $\mu_I$ & $\mu_S$ & $\psi_{II}$ & $\psi_{SS}$ & $\psi_{IS}$ & $\sigma^2_\epsilon$\\
\midrule
1 & PSR & $13.111$ & $0.030$ & $2.182$ & $0.087$ & $-0.186$ & $2.804$\\
 & EMM & $13.112$ & $0.030$ & $2.181$ & $0.086$ & $-0.185$ & $2.803$\\
 & LG & $13.111$ & $0.030$ & $2.181$ & $0.087$ & $-0.185$ & $2.804$\\
\addlinespace
2 & PSR & $11.261$ & $-0.711$ & $2.928$ & $0.188$ & $-0.209$ & $4.988$\\
 & EMM & $11.265$ & $-0.708$ & $2.932$ & $0.191$ & $-0.208$ & $4.982$\\
 & LG & $11.263$ & $-0.709$ & $2.930$ & $0.190$ & $-0.208$ & $4.985$\\
\bottomrule
\end{tabular}
\par\medskip
Panel B: Class-membership parameters\par\smallskip

\begin{tabular}{lrrrr}
\toprule
Model & Intercept & Age & Grip strength & BMI\\
\midrule
PSR & $-0.2868$ & $0.1024$ & $-0.0563$ & $-0.1695$\\
EMM & $-0.2772$ & $0.1029$ & $-0.0565$ & $-0.1705$\\
LG & $-0.2821$ & $0.1027$ & $-0.0564$ & $-0.1700$\\
\bottomrule
\end{tabular}
\par\smallskip
\raggedright\footnotesize
\textit{Note.} LG denotes the no-DE base model fitted in LatentGOLD. Panel B reports coefficients for membership in Class 2 relative to Class 1, with covariates on their original scales.
\end{minipage}
\end{table}

\FloatBarrier

\section{Simulated Data Example}

In this illustration, we simulated a dataset from a population model with known parameter settings and DE structure to examine DE structure recovery and parameter recovery using the PSR and EMM pipelines. This dataset contains 400 individuals and was generated from a three-class GMM with six repeated measures and three continuous covariates ($x_q\sim N(0,1), q =1,2,3$). Three covariates are mutually independent and used to predict both class membership and growth factors. Specifically, from 18 candidate DEs, only 10 are activated. We report the specific parameter settings in Appendix Table~\ref{tab8: pop_params_K3}. We focus on DE detection when the number of classes is fixed. We focused on six three-class GMM fits. Specifically, we fitted a three-class GMM on this dataset using both the PSR and EMM pipelines to detect the DE structure and estimate parameters. As in the two real data illustrations, we first ran both pipelines on an initial grid of $\lambda$ and then on the refined grid. We initialized both pipelines and refined the \(\lambda\) grid as described in Appendix A. In addition, we refit each selected model in LG under the same selected DE structure and model constraints for numerical verification. We also fitted a base model with no DEs in LG to compare the parameter recovery when all DEs are omitted, and fitted a model with the true DE structure as a benchmark and compared it with the selected models. The analysis R code can be found in the first author's GitHub.

Table~\ref{tab5:sim1-model-fit} shows the model fit measures and selected number of DEs for six models, together with the false positive rates (FPR) and false negative rates (FNR) for PSR and EMM. More precisely, the EMM selected a 9-DE model with no false positives (FPR = 0), whereas PSR selected an 11-DE model with two false positives (FPR = 0.25). Both pipelines recovered nine of the ten true non-zero DEs (FNR = 0.10). Neither pipeline generated the true DE structure. Compared with the base (LG) model, the selected models with DEs have lower modified BIC and higher LL values. Compared with the true (LG), the PSR-selected model had a lower LL and a higher modified BIC. The EMM-selected model also had a lower LL, but its modified BIC was slightly lower than that of the true (LG) by 0.78. Moreover, the LL values for each selected model are consistent with the corresponding LG refitted models, with similar LL values.

\begin{table}[t!]
\centering
\begin{threeparttable}
\captionsetup{labelfont=bf,textfont=it,labelsep=newline,justification=raggedright,singlelinecheck=false}
\caption{Model Fit for the Simulated Data}
\label{tab5:sim1-model-fit}

\begin{tabular}{lrrrrrr}
\toprule
Model & LL & DEs & Modified BIC & $\Delta$ Modified BIC & FPR & FNR\\
\midrule
Base (LG) & -3738.55 & 0 & 7477.10 & 0.00 & \textemdash{} & \textemdash{}\\
PSR & -3624.08 & 11 & 7314.07 & -163.04 & 0.250 & 0.100\\
LG-PSR & -3624.08 & 11 & 7314.06 & -163.04 & \textemdash{} & \textemdash{}\\
EMM & -3625.91 & 9 & 7305.74 & -171.37 & 0.000 & 0.100\\
LG-EMM & -3625.91 & 9 & 7305.74 & -171.37 & \textemdash{} & \textemdash{}\\
\addlinespace
True (LG) & -3623.30 & 10 & 7306.52 & -170.58 & \textemdash{} & \textemdash{}\\
\bottomrule
\end{tabular}
\begin{tablenotes}[flushleft]
\small
\item[] \textit{Note.} LL = log-likelihood; DEs = direct effects. $\Delta$ Modified BIC is relative to the base model in this table. The true (LG) model uses the true DE structure estimated by LG. FPR is the false positive rate, and FNR is the false negative rate.
\end{tablenotes}
\end{threeparttable}
\end{table}

Next, we examine the estimation errors in the class-specific regression parameters of growth factors under the selected DE structures (Table~\ref{tab6:sim1-de-errors}). For the true DEs retained by both pipelines, absolute estimation errors were below 0.10 except for the effects of $x_1$ on the latent intercept in Classes 1 and 2. Compared to the base (LG), the models with DEs have smaller errors in most regression means of growth factors. In class 2, the error in $\mu_I$ decreased from 0.595 in Base (LG) to 0.238 in PSR and 0.235 in EMM, but remained larger than the error of 0.070 in True (LG). Both pipelines omit the $x_3$ effect on the latent intercept of Class 2, which may result in larger errors in $\mu_I$. This effect and the retained effect of $x_1$ on the same intercept both had a population value of 0.300. Their estimates in True (LG) were 0.213 and 0.535, respectively. Note that most parameter estimates from the selected models were close to those from True (LG), although they still differed from the population values. For the class membership parameters, the logistic regression parameters of the selected models are generally close to the True (LG). Appendix Table~\ref{tab7:sim1-gate-errors} reports estimation errors for the class-membership coefficients and gives their population values.

\begin{table}[t!]
\centering
\small
\setlength{\tabcolsep}{3pt}
\begin{threeparttable}
\captionsetup{labelfont=bf,textfont=it,labelsep=newline,justification=raggedright,singlelinecheck=false}
\caption{Estimation Errors in Growth-Factor Regression Parameters}
\label{tab6:sim1-de-errors}

\begin{tabular}{clrrrrrrrr}
\toprule
 & & \multicolumn{4}{c}{Latent intercept} & \multicolumn{4}{c}{Latent slope}\\
\cmidrule(lr){3-6}\cmidrule(lr){7-10}
Class & Model & $\mu_I$ & $x_1$ & $x_2$ & $x_3$ & $\mu_S$ & $x_1$ & $x_2$ & $x_3$\\
\midrule
1 & Base (LG) & -0.059 & \textemdash{} & \textemdash{} & \textemdash{} & -0.070 & \textemdash{} & \textemdash{} & \textemdash{}\\
 & PSR & 0.029 & 0.141 & \textemdash{} & -0.097 & -0.062 & \textemdash{} & -0.048 & 0.015\\
 & LG-PSR & 0.030 & 0.143 & \textemdash{} & -0.097 & -0.063 & \textemdash{} & -0.048 & 0.015\\
 & EMM & 0.033 & 0.145 & \textemdash{} & -0.099 & -0.063 & \textemdash{} & -0.048 & 0.015\\
 & LG-EMM & 0.034 & 0.145 & \textemdash{} & -0.099 & -0.063 & \textemdash{} & -0.048 & 0.015\\
 & True (LG) & 0.020 & 0.138 & \textemdash{} & -0.089 & -0.061 & \textemdash{} & -0.048 & 0.014\\
\addlinespace
2 & Base (LG) & 0.595 & \textemdash{} & \textemdash{} & \textemdash{} & 0.084 & \textemdash{} & \textemdash{} & \textemdash{}\\
 & PSR & 0.238 & 0.186 & \textemdash{} & \textemdash{} & -0.046 & -0.005 & \textemdash{} & -0.029\\
 & LG-PSR & 0.239 & 0.185 & \textemdash{} & \textemdash{} & -0.047 & -0.005 & \textemdash{} & -0.029\\
 & EMM & 0.235 & 0.189 & \textemdash{} & \textemdash{} & -0.067 & 0.000 & \textemdash{} & \textemdash{}\\
 & LG-EMM & 0.235 & 0.189 & \textemdash{} & \textemdash{} & -0.067 & 0.000 & \textemdash{} & \textemdash{}\\
 & True (LG) & 0.070 & 0.235 & \textemdash{} & -0.087 & -0.062 & -0.001 & \textemdash{} & \textemdash{}\\
\addlinespace
3 & Base (LG) & 0.030 & \textemdash{} & \textemdash{} & \textemdash{} & 0.116 & \textemdash{} & \textemdash{} & \textemdash{}\\
 & PSR & -0.009 & 0.032 & -0.117 & -0.018 & 0.029 & \textemdash{} & \textemdash{} & 0.028\\
 & LG-PSR & -0.010 & 0.032 & -0.117 & -0.018 & 0.028 & \textemdash{} & \textemdash{} & 0.028\\
 & EMM & -0.050 & 0.006 & \textemdash{} & -0.009 & 0.027 & \textemdash{} & \textemdash{} & 0.028\\
 & LG-EMM & -0.050 & 0.006 & \textemdash{} & -0.009 & 0.027 & \textemdash{} & \textemdash{} & 0.028\\
 & True (LG) & -0.055 & 0.006 & \textemdash{} & -0.010 & 0.021 & \textemdash{} & \textemdash{} & 0.027\\
\bottomrule
\end{tabular}
\begin{tablenotes}[flushleft]
\footnotesize
\item[] \textit{Note.} Numeric entries are estimation errors ($\widehat{\theta}-\theta_0$) on the raw covariate scale. Class labels follow the generating model. $\mu_I$ and $\mu_S$ are the growth-factor means at $\mathbf{x}=\mathbf{0}$. A dash indicates that the coefficient was fixed at zero and its estimation error is not displayed. True (LG) is fitted with the true DE structure using LatentGOLD. LG-PSR and LG-EMM are the refitted models with the same selected DE structure using LatentGOLD by PSR and EMM, respectively.
\end{tablenotes}
\end{threeparttable}
\end{table}


Figure~\ref{fig:sim-trajectories} shows the class-specific growth trajectories of six models and the corresponding class proportions. More precisely, both pipelines and their corresponding refitted models produced growth trajectories very close to the trajectories of the True (LG). Compared to the Base (LG), the selected models produced trajectories that are closer to the population trajectories, especially for class 2, although some deviations remained at the later time points for class 1. The estimated class proportions were also close to the generated class proportions in this dataset ($\pi^{(1)}/\pi^{(2)}/\pi^{(3)}=0.310/0.245/0.445$). Focusing on individual class assignments, compared to the generated class assignments, the Base (LG) has an ARI of 0.871, while the selected models and the True (LG) have ARI values of 0.911, indicating better recovery of the generating classes in this dataset. Among the models with DEs, the assignments are highly consistent with pairwise ARI values of 1.

\begin{figure}[t!]
  \centering
  \resizebox{0.80\linewidth}{!}{%
\input{Figures/fig2_sim_trajectories}
  }
  \caption{Model-implied trajectories of the three-class growth mixture models. Solid lines: fitted marginal means; dashed lines: generating-model marginal means. Class labels are adjusted to follow generating classes. Percentages are the class proportions.}
  \label{fig:sim-trajectories}
\end{figure}

\FloatBarrier

\section{Discussion}
In GMMs, covariates may predict class membership, class-specific growth factors, or both. In real settings, researchers are unlikely to know the specific structure of covariate effects on each part of GMMs. Misspecifying the DEs can bias the parameter estimates and even result in a different class structure. In this paper, we focus on DEs from covariates on class-specific growth factors and apply frequentist regularization to detect class-specific DEs in GMMs with a fixed number of classes. We developed an EM-MM algorithm to estimate a penalized GMM and detect DEs. We considered two pipelines, PSR and EMM, which combine penalized selection with unpenalized refitting but differ in when the refitting step is performed. Here, we used two real data examples to illustrate the detection and interpretation of GMMs with and without DEs, and one simulated data example with a known population model to examine the recovery of the DE structures and parameter estimates. Moreover, we refit the GMMs with the same selected DE structures and constraints using LG for numerical verification. 

The proposed EM-MM algorithm detects class-specific DEs on the growth factors, and estimates penalized GMMs with a given number of classes and a constrained residual covariance matrix ($\boldsymbol{\Theta}_\epsilon^{(k)}=\sigma^{2(k)}\mathbf{I}_T$). After modeling the DE structure, the within-class densities are conditional on the corresponding covariates. The estimated class-specific trajectories and individual class assignments can be altered, forming different latent classes. In the C19PRC example, the two-class GMMs with and without DEs yielded different estimated growth trajectories and individual class assignments. This illustrates that the interpretation of the fitted classes can change and depend on the DE specification even when the number of classes is fixed. In a GMM without DEs, each class has an expected growth trajectory that is common across covariate values. With class-specific DEs, each class can be described by its expected trajectory at reference covariate values. In other words, the DEs can enrich our understanding of these classes by capturing how covariates are associated with the latent intercept and slope within that class.
Several modeling specification choices, including the number of classes, the residual covariance structure, and the specification of DEs, jointly shape how a GMM accounts for variation in repeated measures. To focus on the DE selection, we compared candidate DE structures within each analysis while holding the number of classes and the structure of the residual covariance matrix fixed. Under these specifications, covariates can be associated with the repeated measures through their effects on class membership probabilities and their DEs on growth factors. However, when the number of classes is varied, these associations can also be expressed via differences in class-specific trajectories. More precisely, when we decide the class number before including the covariates, omitting these covariates with DEs results in different within-class densities relative to the normality assumptions of GMMs, leading to identifying a different number of classes to compensate for these differences under certain conditions \parencite{liInclusionCovariatesClass2011}. Additional classes may capture some of the variation that would otherwise be modeled through within-class DEs. In the subsequent analysis including covariates, the additional improvement in model fit from including DEs may differ across models with different numbers of classes, thereby impacting whether these DEs are retained by selection criteria. The residual covariance structure can also affect the number of classes selected during class enumeration \parencite{DialloMorinLu2016}. Even when the number of classes is fixed, the improvement in model fit from including a DE may depend on how the residual variances and covariances are specified. Given the complexity of model specification in GMMs, the selected DEs should be interpreted as within-class associations given the model specification used in each analysis.

In this study, we compared the PSR and EMM pipelines for selecting models with different DE structures. Both pipelines combine the penalized estimation and unpenalized refitting steps to reduce the shrinkage bias on the coefficients, but differ on when to conduct the refitting step. For the PSR, we adapted the strategy from relaxed lasso proposed by \textcite{meinshausenRelaxedLasso2007}, which performs refitting under the selected DE structure after convergence of the penalized estimations. The EMM incorporates unpenalized refitting under the selected DE structure within each EM iteration. This refitting strategy is proposed by \textcite{wangUsingLassoAdaptive2023} for IRT models. We extend this strategy to GMMs and combine it with our proposed algorithm by using an MM approximation of the lasso term. 
And to facilitate the selection process, we use warm starts in both pipelines. More precisely, the estimated parameters of the model with the previous $\lambda$ are used as starting values of the model with the next $\lambda$.
The two pipelines selected the same DE structure in each empirical example. In the simulated dataset, both pipelines successfully recovered nine of the ten population DEs, and PSR retained two effects whose population coefficients were zero. Recovering the exact population DE structure depends on the candidate structures generated along the tuning path and on the criterion used to compare them. 
In the simulated dataset, the population DE structure is not included in the candidate DE structure set of both pipelines. We separately fitted a model with the population DE structure by LG (True[LG]) and compared its modified BIC with the values for the models selected by PSR and EMM. The true(LG) model had a lower modified BIC than the model selected by PSR, while it had a slightly higher modified BIC than the model selected by EMM, by 0.78. In the EMM pipeline, the modified BIC selected a model that retained nine of ten population DEs. This indicated that, given the current model specifications, the improvement in model fit by estimating one more DE did not offset the penalty imposed on model complexity by modified BIC. This indicates that the selected model based on modified BIC does not correspond to the model with population DE structure. Despite omitting one true DE, the selected model by EMM yielded the same individual class assignments as the True(LG) model, but had a larger estimation error for $\mu_I$ in Class 2. Thus, in this dataset, a lower modified BIC did not imply more accurate class assignments or parameter estimates. In GMMs, the goals of recovering population DE structure, recovering population classification, and accurately estimating parameters are related but distinct, and should be assessed separately when evaluating models selected by modified BIC.

\subsection{Limitations, future directions, and practical considerations}
There are some limitations. In this paper, we focus on DE detection in GMMs with a fixed number of classes. 
Future studies could examine whether allowing for class-specific DEs on the growth factors affects class enumeration results. One approach would restrict covariate effects to class membership, but this is risky due to model misspecification from omitting DEs. The other would include the same covariates as predictors of class membership and use the proposed pipelines to select DEs for each candidate number of classes. In a simulation study, we could compare how often each approach recovers the population number of classes. Moreover, we also assumed that the residuals of repeated measures were uncorrelated across time points and that the residual variance was constant over time within each class  ($\boldsymbol{\Theta}_{\epsilon}^{(k)}=\sigma^{2(k)}\mathbf{I}_T$). In GMMs, the residual structure can affect model convergence, the identified number of classes, and the corresponding parameter estimates, which recent studies have highlighted \parencite{DialloMorinLu2016,McNeish2020,mcneish2023nonconvergence,vanderNest2026Robustness}. Future studies can examine the sensitivity of the selection DE structure when allowing time-varying and correlated residual structure.

In the proposed pipeline, we use warm starts to facilitate the search process. The starting values are important for numerical estimation of the non-convex likelihood of GMMs \parencite{hippLocalSolutionsEstimation2006}. In this case, the influence of solutions from earlier $\lambda$ may persist along the tuning path and affect the selected DE structure. Given this dependence, the DEs that are already being penalized to zero may be hard to reactivate in the subsequent searches. Future studies could explore the impact of warm starts on the DE detections in the non-convex GMMs. Moreover, we adapted the EMM refitting strategy proposed by \textcite{wangUsingLassoAdaptive2023}. They applied coordinate descent and combined it with soft-thresholding methods for updating coefficients. The EMM incorporates unpenalized refitting within each EM iteration. At the unpenalized refitting step, we remove the penalty and turn to maximize the expected complete-data log-likelihood, rather than the penalized complete-data log-likelihood. Consequently, the objective function changes within an iteration. The monotonicity of the EM algorithm might not directly generalize to the EMM algorithm. Further research can examine convergence properties and numerical stability of this EMM implementation in GMMs.

In the proposed algorithm, we use the same numerical values of $\lambda$ across classes. While the classes are weighted by the posterior probabilities, classes with smaller weights may experience stronger relative regularization. Future studies can examine the selection accuracy of DE structure and parameter estimation biases under the common $\lambda$ settings, compared with existing variable selection methods for mixture models with adjusted penalties weighted by mixing proportions \parencite{stadler1penalizationMixtureRegression}, especially when class proportions are unequal. In addition, for categorical covariates with more than two levels, the current approach is available for selecting individual DE coefficients after dummy-coding the covariates. Whether the covariate has a DE on a given growth factor within a class, future work can investigate group penalties, such as the group lasso proposed by \textcite{yuanModelSelectionEstimation2006}, for selecting these coefficients jointly within our framework. Moreover, we focus on DEs from covariates on growth factors. An extension of our approach could allow covariates to have DEs on individual repeated measures by imposing a penalty on the corresponding covariate coefficients. However, when jointly considering both DEs on growth factors and repeated measures, it is necessary to consider identification constraints. Future studies could examine which identification constraints would distinguish the two types of DEs when the same covariates are allowed to predict both the growth factors and all repeated measures.

In practice, if researchers have already selected a substantively plausible number of classes by fitting GMMs without covariates DEs, they can hold this number fixed when adding covariates. In the subsequent analysis including covariates, they can then use either PSR or EMM to detect DEs on the growth factors and consider whether the selected effects are substantively meaningful. Researchers can also assess the robustness of the selected DE structure by comparing the effects retained by the two pipelines in corresponding classes.

\section*{Data availability}
The data from the COVID-19 Psychological Research Consortium (C19PRC)
study are publicly available on the Open Science Framework
(\url{https://osf.io/v2zur/files/}). The China Health and Retirement
Longitudinal Study (CHARLS) data are available through the CHARLS data
portal (\url{https://charls.charlsdata.com/}) after registration and
approval of the access request. The simulated dataset can be reproduced
using the R script that is available in the first author's GitHub repository.

\section*{Code availability}
We provide the R code to implement the proposed EM--MM algorithm and the PSR and EMM pipelines, along with the script used to analyze all three datasets, in the first author's GitHub repository.

\section*{Competing interests.}
The authors declare no competing interests.

\printbibliography

\appendix

\section{Initialization and Penalty Parameter Grid Refinement}
For each dataset, we first fitted an unpenalized GMM in \textsc{LatentGOLD} that included all candidate DEs. We used the resulting parameter estimates as starting values for both PSR and EMM.
In the C19PRC dataset, we first set the number of $\lambda$ grid points to 40 and ran both PSR and EMM using this initial grid. The lowest modified BIC values were obtained at $\lambda \approx 34.639$ for PSR and $\lambda \approx 50.401$ for EMM. Then, we defined a common refinement interval for both pipelines from $\lambda = 23.8059401$ to $\lambda = 60.7962123$, covering the neighborhoods of the lowest modified BIC for both pipelines. Specifically, for the refined interval, we retained all values in the initial grid and added $\lambda$ values spaced 0.5 apart within this interval. Both pipelines were then rerun using the same refined grid. 

In the CHARLS and the simulated dataset, we replicated the above process. Specifically, we first ran the initial $\lambda$ grid with 40 values. Then, the refined interval for the CHARLS is set from $\lambda = 58.582845$ to $\lambda = 138.342888$, for the simulated dataset is set from $\lambda=37.3613567$ to $\lambda = 115.0938354$.

\section{Simulated Dataset Tables}

\begin{table}
\centering
\small
\begin{threeparttable}
\captionsetup{labelfont=bf,textfont=it,labelsep=newline,justification=raggedright,singlelinecheck=false}
\caption{Estimation Errors in Class-Membership Regression Parameters}
\label{tab7:sim1-gate-errors}

\begin{tabular}{clrrrr}
\toprule
Class & Model & Intercept & $x_1$ & $x_2$ & $x_3$\\
\midrule
2 & Base (LG) & -0.080 & 0.243 & -0.077 & -0.077\\
 & PSR & -0.227 & 0.119 & -0.115 & 0.048\\
 & LG-PSR & -0.234 & 0.120 & -0.115 & 0.052\\
 & EMM & -0.246 & 0.116 & -0.106 & 0.062\\
 & LG-EMM & -0.246 & 0.115 & -0.106 & 0.062\\
 & True (LG) & -0.228 & 0.115 & -0.111 & 0.039\\
  & $\upgamma^{(2)}$ & -0.400 & 0.600 & -0.300 & 0.500\\
\addlinespace
3 & Base (LG) & -0.174 & -0.136 & 0.013 & -0.138\\
 & PSR & -0.127 & -0.164 & 0.035 & -0.076\\
 & LG-PSR & -0.126 & -0.163 & 0.035 & -0.076\\
 & EMM & -0.122 & -0.159 & 0.028 & -0.074\\
 & LG-EMM & -0.121 & -0.158 & 0.027 & -0.073\\
 & True (LG) & -0.098 & -0.141 & 0.013 & -0.083\\
& ${\upgamma}^{(3)}$ & 0.300 & -0.200 & 0.400 & -0.300\\
\bottomrule
\end{tabular}
\begin{tablenotes}[flushleft]
\footnotesize
\item[] \textit{Note.} Values are estimation errors ($\widehat{\theta}-\theta_0$) on the raw covariate scale. Class labels follow the generating model. All logits use Class 1 as the reference.  $\upgamma^{(2)}$ and  $\upgamma^{(3)}$ are the population parameters of class-membership regression for Class 2 and Class 3 respectively.
\end{tablenotes}
\end{threeparttable}
\end{table}

\begin{table}
\centering
\small
\begin{threeparttable}
\captionsetup{
    labelfont=bf,
    textfont=it,
    labelsep=newline,
    justification=raggedright,
    singlelinecheck=false
}
\caption{Population Parameter Values for the Simulated Dataset}
\label{tab8: pop_params_K3}

\begin{tabular}{lrr@{\hspace{2em}}rr@{\hspace{2em}}rr}
\toprule
\multicolumn{7}{l}{\textit{Panel A: Within-class parameters}}\\
\addlinespace
Parameter
 & $\eta_I^{(1)}$ & $\eta_S^{(1)}$
 & $\eta_I^{(2)}$ & $\eta_S^{(2)}$
 & $\eta_I^{(3)}$ & $\eta_S^{(3)}$\\
\midrule
$\alpha^{(k)}$
 & 0 & 0.500
 & 3.000 & -0.500
 & 6.000 & 0.200\\
$\beta^{(k)}_{x_1}$
 & 0.500 & 0
 & 0.300 & 0.200
 & -0.300 & 0\\
$\beta^{(k)}_{x_2}$
 & 0 & 0.200
 & 0 & 0
 & 0 & 0\\
$\beta^{(k)}_{x_3}$
 & -0.300 & 0.200
 & 0.300 & 0
 & 0.200 & -0.300\\
\addlinespace
Variance ($\psi_{II},\psi_{SS}$)
 & 0.400 & 0.100
 & 0.350 & 0.150
 & 0.450 & 0.200\\
Covariance ($\psi_{IS}$)
 & \multicolumn{2}{c}{0.100}
 & \multicolumn{2}{c}{0.110}
 & \multicolumn{2}{c}{0.100}\\
Residual variance ($\sigma_\epsilon^2$)
 & \multicolumn{2}{c}{0.500}
 & \multicolumn{2}{c}{0.550}
 & \multicolumn{2}{c}{0.400}\\
\midrule
\multicolumn{7}{l}{\textit{Panel B: Class-membership parameters}}\\
\addlinespace
Parameter
 & \multicolumn{3}{c}{Class 2}
 & \multicolumn{3}{c}{Class 3}\\
\cmidrule(lr){2-4}\cmidrule(lr){5-7}
$\gamma_0^{(k)}$
 & \multicolumn{3}{c}{-0.400}
 & \multicolumn{3}{c}{0.300}\\
$\gamma_{x_1}^{(k)}$
 & \multicolumn{3}{c}{0.600}
 & \multicolumn{3}{c}{-0.200}\\
$\gamma_{x_2}^{(k)}$
 & \multicolumn{3}{c}{-0.300}
 & \multicolumn{3}{c}{0.400}\\
$\gamma_{x_3}^{(k)}$
 & \multicolumn{3}{c}{0.500}
 & \multicolumn{3}{c}{-0.300}\\
\bottomrule
\end{tabular}

\begin{tablenotes}[flushleft]
\footnotesize
\item[] \textit{Note.}
$\eta_I$ and $\eta_S$ denote the latent intercept and slope factors,
respectively. The $\alpha^{(k)}$ entries represent the expected
growth-factor values when all covariates equal zero.
The $\beta_{x_j}^{(k)}$ entries represent the DEs of covariate $x_j$
on the growth factor indicated by the column.
The $\gamma_0^{(k)}$ and $\gamma_{x_j}^{(k)}$ parameters are the
intercepts and covariate coefficients of the class-membership
multinomial logit model, respectively, with Class 1 as the reference class.
\end{tablenotes}

\end{threeparttable}
\end{table}

\section{Covariates Transformation}

As defined in the model specification section, we let $\mathbf{x}_i$ and $\mathbf{x}_i^{\mathrm{raw}}$ denote the vector of covariates for individual $i$ on the standardized and raw scale of covariates, respectively. The $\bar{\mathbf{x}}_i$ and $\mathbf{S}$ are the corresponding vector of sample means and diagonal matrix of sample standard deviations.

For the within-class growth factors, we have the model-implied mean as
\begin{equation}
\begin{aligned}
\boldsymbol{\upalpha}^{(k)}
+\mathbf{B}^{(k)}\mathbf{x}_i
&=
\boldsymbol{\upalpha}^{(k)}
+\mathbf{B}^{(k)}\mathbf{S}^{-1}
\left(
\mathbf{x}_i^{\mathrm{raw}}
-\overline{\mathbf{x}}
\right)\\
&=
\boldsymbol{\upalpha}_{\mathrm{raw}}^{(k)}
+\mathbf{B}_{\mathrm{raw}}^{(k)}
\mathbf{x}_i^{\mathrm{raw}},
\end{aligned}
\end{equation}
where the parameters on the original covariate scales are
\begin{equation}
\begin{aligned}
\mathbf{B}_{\mathrm{raw}}^{(k)}
&=
\mathbf{B}^{(k)}\mathbf{S}^{-1},\\
\boldsymbol{\upalpha}_{\mathrm{raw}}^{(k)}
&=
\boldsymbol{\upalpha}^{(k)}
-
\mathbf{B}_{\mathrm{raw}}^{(k)}
\overline{\mathbf{x}}^{\mathrm{raw}}.
\end{aligned}
\end{equation}

The same transformation applies to the class-membership regression. Taking class 1 as the reference class, the corresponding coefficients on the original covariate scales are
\begin{equation}
\begin{aligned}
\boldsymbol{\gamma}_{\mathrm{raw}}^{(k)}
&=
\mathbf{S}^{-1}\boldsymbol{\gamma}^{(k)},\\
\gamma_{0,\mathrm{raw}}^{(k)}
&=
\gamma_0^{(k)}
-
{\boldsymbol{\gamma}_{\mathrm{raw}}^{(k)}}^{\prime}
\overline{\mathbf{x}}.
\end{aligned}
\end{equation}


\end{document}